\documentclass[twocolumn,amsthm]{autart}
\newcommand{\sht}{\global\looseness=-1\relax}%
\AtBeginDocument{\renewcommand{\paragraph}[1]{\par\noindent\textbf{#1}\hspace{1em}\ignorespaces}}\def\figwx{1.0cm}%
\def\lenxlabel{$H'$ (days)}\def\lenylabel{Share identified}\def\leglift{1.24}%
\usepackage{amsmath,amssymb,amsthm,booktabs}
\usepackage{url}
\usepackage{tikz}
\usetikzlibrary{arrows.meta,positioning,fit,backgrounds,calc}
\usepackage{pgfplots}
\usepgfplotslibrary{groupplots}
\pgfplotsset{compat=1.18}
\definecolor{srsA}{HTML}{257DE0}
\definecolor{srsB}{HTML}{F47230}
\definecolor{srsC}{HTML}{00B894}
\newtheorem{definition}{Definition}
\newtheorem{lemma}{Lemma}
\newtheorem{proposition}{Proposition}
\newtheorem{corollary}{Corollary}
\theoremstyle{remark}
\newtheorem{remark}{Remark}
\theoremstyle{plain}
\newtheorem{assumption}{Assumption}

\newtheorem{problem}{Problem}
\newcommand{\col}{\operatorname{col}}
\newcommand{\row}{\operatorname{row}}
\newcommand{\rank}{\operatorname{rank}}
\newcommand{\dex}{d_{\mathrm{ex}}}
\newcommand{\one}{\mathbf{1}}

\newcommand{\apx}[2]{Supplement~#2}
\newenvironment{widetable}{\begin{table*}[t]}{\end{table*}}
\newcommand{\shnew}[1]{\ifdefined\showshort{\color{blue!75!black}#1}\else#1\fi}

\begin{document}

\newcommand{\papertitle}{Storage limits and the local identifiability of regional plans in receding-horizon control}
\newcommand{\abstracttext}{Predictive controllers often track references set by another layer and not logged, while their states, inputs and
applied actions are. We study which parts of such a reference a known controller's logged actions determine. We consider a receding-horizon controller that steers a storage network's regional totals towards a schedule of targets and applies each solution's first action, so successive solutions share schedule entries.
We call the targets read at the start of a window of logged actions the current plan, and study its local identification
at the true schedule, i.e.\ which of its combinations the window fixes to first order when later targets are unknown.
We first show that, without node-level costs or active storage limits, any window reveals at most $R$ combinations of the current plan for $R$ regions. Then, with other active constraints held fixed, we give an exact condition under which one
binding storage limit later in the horizon adds an identified combination, a condition under
which this gain remains with later targets unknown, and show that limits on the level the applied
action reaches never add one. Empirically, in four configurations of synthetic networks with two or three nodes per region, a small action cost and no
node-level costs, ten-action windows identify the full current plan in about half to two thirds of the
windows analysed exactly at every call, and in none of those that remain exactly analysed without storage limits. Lastly, using a simple estimator, we show that identification need not make estimates reliable.
}

\begin{frontmatter}
\title{\papertitle}
\author{Filipe Rodrigues}\ead{rodr@dtu.dk}
\address{Department of Technology, Management and Economics, Technical University of Denmark, Akademivej 358, 2800 Kgs.\ Lyngby, Denmark}
\begin{abstract}\abstracttext\end{abstract}
\end{frontmatter}

\section{Introduction}\label{sec:intro}

\shnew{Predictive controllers are often given their references by another layer. In hierarchical control, an upper layer
computes set-points or reference trajectories that a lower-level model predictive controller tracks under constraints
\cite{scattolini2009architectures}, for example in building climate control \cite{drgona2020all}, in drinking-water
networks \cite{ocampo2013application}, and in learning-based network control, where a learned policy sets desired
states that an optimiser turns into feasible flows \cite{gammelli2023graph,schmidt2025offline}. While the
controller's states, inputs and applied actions are usually logged, the reference need not be, since it may be kept
in another system or recomputed at every step. Anyone who must audit the upper layer, or learn it from logged
operation, is then faced with the question of which parts of the reference the logs determine. For example, if two
references that differ in the relevant direction produce the same logged actions, these actions cannot establish whether a
region ran low because the planner asked for a low total or because of how the lower-level controller carried out
the request. Similarly, methods that learn the upper layer offline by inverting the lower-level optimiser
\cite{schmidt2025offline} then train, along such a direction, on a choice made by the inversion rather than on the
reference that was used. For a confidential reference, a related question is how much of it logged data disclose,
which has been studied under a different observation model \cite{umsonst2021confidentiality}. As we show in this paper, which parts of the reference the logs determine is not simply a matter of collecting longer
logs, since a constraint that binds can reveal parts of the reference that would otherwise stay hidden.}

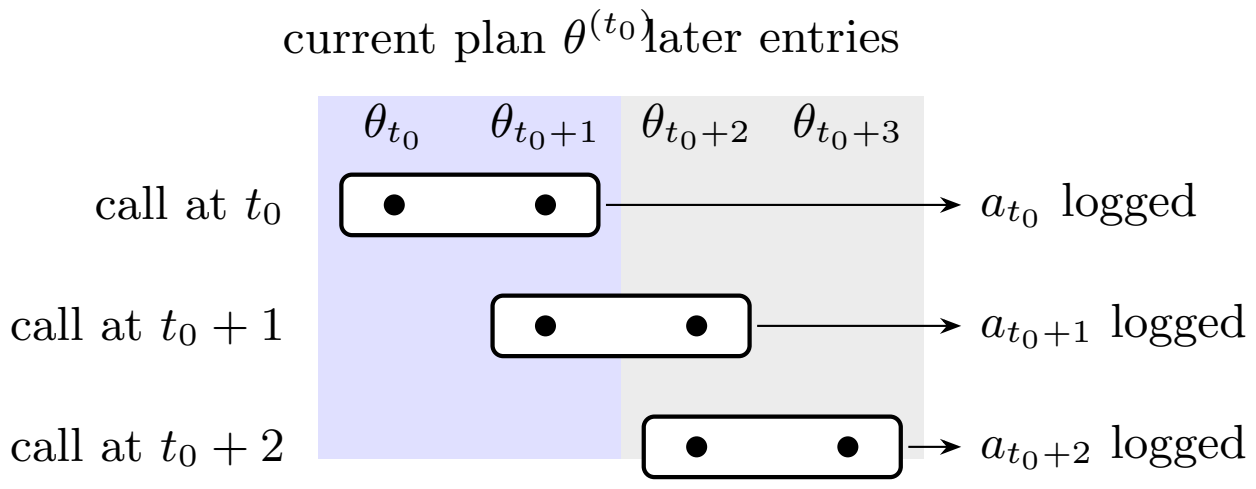
\begin{figure}[t]
\centering
\begin{tikzpicture}[x=\figwx,y=0.8cm,font=\footnotesize,
  box/.style={draw,thick,rounded corners=2pt,fill=white,minimum height=0.45cm},
  dot/.style={circle,fill=black,inner sep=1.4pt}]
  \fill[blue!12] (-0.5,-2.45) rectangle (1.5,0.55);
  \fill[gray!15] (1.5,-2.45) rectangle (3.5,0.55);
  \node at (0.5,1.05) {current plan $\theta^{(t_0)}$};
  \node at (2.5,1.05) {later entries};
  \foreach \i/\lab in {0/{\theta_{t_0}},1/{\theta_{t_0+1}},2/{\theta_{t_0+2}},3/{\theta_{t_0+3}}}
    \node at (\i,0.3) {$\lab$};
  \foreach \j/\lab/\alab in {0/{t_0}/{a_{t_0}},1/{t_0+1}/{a_{t_0+1}},2/{t_0+2}/{a_{t_0+2}}} {
    \node[anchor=east] at (-0.6,-\j-0.35) {call at $\lab$};
    \draw[box] (\j-0.35,-\j-0.6) rectangle (\j+1.35,-\j-0.1);
    \node[dot] at (\j,-\j-0.35) {};
    \node[dot] at (\j+1,-\j-0.35) {};
    \draw[-{Stealth[length=4pt]}] (\j+1.4,-\j-0.35) -- (3.75,-\j-0.35)
      node[right] {$\alab$ logged};
  }
\end{tikzpicture}
\caption{A window of $H' = 3$ calls with horizon $H = 2$, starting at time $t_0$. Each call reads two entries of the
schedule (dots) and applies one action, which is logged ($a_{t_0+j}$ is the action applied at $t_0+j$). The window
reads four entries: the current plan $\theta^{(t_0)} = (\theta_{t_0}, \theta_{t_0+1})$ of its first call (blue),
which we want to identify, and two later entries (grey), which are unknown.}
\label{fig:windows}
\end{figure}

In this paper, we study this question for a receding-horizon tracking controller, which we refer to as the
\emph{executor}, operating on a network of storage nodes grouped into regions. The executor is called once at every
time step, and each call solves a quadratic programme that steers the regional totals towards targets for the next
$H$ steps, and only the first action of its solution is applied. As is well known from explicit model predictive
control \cite{bemporad2002explicit}, the solution of such a programme is a piecewise affine function of the targets.
More precisely, for fixed levels and forecasts, the space of targets splits into polyhedral sets, which we refer to as
\emph{pieces}, in the interior of each of which the same constraints are active and the actions are affine in the
targets. Our analysis works on these pieces.
The targets come from a single schedule, set by a planner. More
precisely, the call at time $t$ reads the entries $\theta_t,\dots,\theta_{t+H-1}$, which we refer to as its
\emph{current plan}, while the call at $t+1$ reads $\theta_{t+1},\dots,\theta_{t+H}$. Successive calls therefore share
all but one entry, and each call reads one entry that no earlier call has read (Fig.~\ref{fig:windows}). As a
consequence, a window of logged actions depends both on the current plan of its first call and on later entries that
are unknown. The question we ask is then which linear combinations of that current plan the window identifies,
locally at the true schedule, when the later entries are left free.

\shnew{Without storage limits, the logged actions leave much of the plan undetermined. More precisely, we show that,
without storage limits and without costs on individual node levels, a window of any length determines at most $R$
combinations of the $HR$ entries of its current plan, where $R$ is the number of regions, since the executor only
tracks regional totals and each later call reads a new target, a change of which can offset any change of that
call's action. However, a binding storage limit later in the horizon can change this picture. In the two-node example
of Section~\ref{sec:worked}, a floor on the predicted level of a node makes the executor transfer flow inside its
region by an amount that depends on the next target, so that the binding floor makes the first action reveal more
about the plan, although one might expect a binding constraint to hide information about the reference.}

Building on this observation, for one binding storage limit and with every other active constraint held fixed, we
give an exact condition under which the limit raises the rank of the first action's response to the plan. In words,
the limit adds a direction exactly when two things hold: it changes the first action in a way that no plan change
could produce without it, and some plan change that leaves the first action unchanged would move the limited level. We also give a condition
under which this gain reaches the current plan of a window when the later entries are unknown. In the
same comparison, we show that limits on the level reached by the applied action never add a direction, which means
that only limits later in the horizon can. We then measure this effect empirically in synthetic networks with a
three-step horizon, a small action cost relative to the tracking cost and no node-level costs. In four configurations with two or three nodes per region, windows of ten logged
actions identify the full current plan in about half to two thirds of the \emph{complete} windows, i.e.\ those in
which we can verify, in exact arithmetic, that every call responds to small plan changes through a single linear map
(Section~\ref{sec:estimand}). In
contrast, when the logged calls are re-solved without storage limits, none of the windows that are complete in both
\sht solves identifies the full current plan, as our result without storage limits predicts. It is also important to keep in mind that identification is local and is evaluated at the true schedule. In fact, in an experiment with one simple estimator, we find that it need not make the fitted plan reliable (Section~\ref{sec:estimator}).

\shnew{Note that the condition for one binding constraint does not use the network structure. It applies to any known,
strictly convex quadratic programme whose linear term is affine in the reference and whose Hessian and constraints do
not depend on it, with the other active rows held fixed and an added row independent of them, such as a building controller that
tracks zone temperature set-points under comfort limits. In contrast, the shares of about half to two thirds given
above are an empirical finding for the storage networks we test.}

\shnew{Inverse optimal control asks which costs or references explain observed optimal behaviour. For example, Li et al.\
\cite{li2026inverse} recover a fixed target from full trajectories of an unconstrained linear-quadratic tracking
problem, whereas in our setting the targets may change over time, the controller is constrained, and only first
actions are logged. Jin et al.\ \cite{jin2021inverse} give a rank condition for recovering cost weights from
incomplete trajectories, and Jin, Li and Fridovich-Keil \cite{jin2026characterizing} characterise identifiability for
unconstrained receding-horizon linear-quadratic regulation (LQR), including unknown linear cost terms that are the
same at every call and at every step of the horizon. Our one-call bound without storage limits is an analogue of their one-step rank result. However, our $HR$
targets vary independently, our bound of $R$ combinations without storage limits comes from the network structure of the executor, and
we add storage limits and a schedule whose entries keep their values across the calls that read them. Menner et al.\
\cite{menner2020constrained,menner2020maximum} estimate the cost parameters of constrained controllers from noisy
trajectories, with the constraints known or selected from candidates built from the data, and Umsonst and Sandberg
\cite{umsonst2021confidentiality} estimate a reference whose dynamics are known. In contrast, we ask which entries of
a time-varying plan the logged first actions determine, without a model of how the schedule evolves. Lastly, Shin et
al.\ \cite{shin2022exponential} show that, in constrained predictive control and under regularity conditions, the sensitivity of the solution at one
stage to a target at another is locally bounded by a term that decays exponentially with the distance between them,
which concerns the forward map from targets to actions rather than our inverse question.

In constrained inverse optimal control, active constraints are usually treated as a difficulty. For instance, Molloy
et al.\ \cite{molloy2020online} do not update their identification matrix when a control bound is active, Chen et
al.\ \cite{chen2023inverse} detect active bounds and report that an earlier recovery-matrix method gives fewer valid
estimates when the bounds bind, and Schlaginhaufen and Kamgarpour \cite{schlaginhaufen2023identifiability} show that
active constraints enlarge the set of rewards consistent with an optimal policy. In contrast, we give a condition
under which one binding constraint raises the rank of the map from the reference to the first action
(Section~\ref{sec:prop}). The condition is an instance of a classical result on the rank of a matrix after a rank-one
change \cite{cline1979rank}, and our contribution lies in what its two parts mean for a reference observed through
first actions, in the distinction between limits on the first and on later predicted levels, and in an example in
which the executor reaches both pieces. Like Hempel et al.\ \cite{hempel2015inverse} and Nguyen et al.\
\cite{nguyen2017constructive}, we start from the piecewise affine solution of a parametric quadratic programme.
However, they build a programme whose solution is a given function, whereas we ask which parameters of a known
programme its logged solutions determine. The closest precedent comes from closed-loop identification of the plant,
where switching between control laws \cite{soderstrom1989system}, or, in a single-input example with a known
reference, an active input bound that creates further affine pieces of a predictive control law \cite{yan2009closed},
can make otherwise uninformative data informative.
Our setting differs in that the unknown is the controller's own reference, with an unknown future schedule, the gain
comes from comparing two pieces that differ by one binding constraint on a future level, and our condition is exact
for one call, with a corollary for a finite window of noise-free data.}

\paragraph{Notation.} For a matrix $A$, $\col A$, $\row A$ and $\ker A$ are its column space, row space and kernel,
and $A^\top$ is its transpose. $\one$ is a vector of ones, $I$ an identity matrix and $\|\cdot\|$ the Euclidean norm.
$(v_1,\dots,v_k)$ stacks vectors into one column. Time steps are indexed by $t$ and the stages of the executor's
horizon by $k$.

\section{Problem setup}\label{sec:setup}

In this section, we describe the network, the executor that controls it, the plan it tracks and what is logged. We then state our assumptions and formulate the problem.

\paragraph{Network.} Consider a directed network of $n$ storage nodes and $m$ edges, where each edge moves flow from one node to
another or, in the case of an \emph{outlet edge}, out of the network. Time advances in steps $t = 0, 1, 2, \dots$.
Although in our examples a step corresponds to a day, nothing in the analysis depends on its length. Let $s_t \in \mathbb{R}^n$ be the node
levels at the start of step $t$, $a_t \in \mathbb{R}^m$ the edge flows during step $t$, and $x_t \in \mathbb{R}^n$ the
exogenous inflows. The levels then evolve as
\begin{equation}\label{eq:dyn}
  s_{t+1} = s_t + B a_t + x_t ,
\end{equation}
where $B \in \mathbb{R}^{n\times m}$ is the node-edge incidence matrix, i.e.\ the column of an internal edge has $-1$ at its
tail and $+1$ at its head, and the column of an outlet edge has a single $-1$. Therefore, internal transfers leave the
network total $\one^\top s_t$ unchanged, and only inflows and outlet flows change it. Furthermore, each edge has a
capacity and each node a storage capacity, such that $0 \le a_t \le \bar a$ and $0 \le s_t \le \bar s$. In the
simulations of Section~\ref{sec:evidence}, the realised levels are clipped to $[0, \bar s]$, and therefore~\eqref{eq:dyn} holds exactly at every step at which no level is clipped.
The nodes are partitioned into $R$ regions, and the matrix $\Phi \in \{0,1\}^{R\times n}$, with
$\Phi_{rv} = 1$ if node $v$ lies in region $r$, maps the node levels to the regional totals $\Phi s_t$.

\paragraph{Executor.} Let $\theta_\tau \in \mathbb{R}^R$ be the target for the regional totals at the end of step
$\tau$. At time $t$, the executor reads the targets $\theta^{(t)} = (\theta_t,\dots,\theta_{t+H-1})$ and solves
\begin{equation}\label{eq:exec}
\begin{aligned}
\min_{a^0,\dots,a^{H-1}}\ & \sum_{k=0}^{H-1} \Bigl( \|\Phi \hat s_{k+1} - \theta_{t+k}\|^2 + \rho\,\|a^k\|^2\\
  & \qquad\quad + \kappa\,\|\hat s_{k+1} - \bar f \bar s\|^2 \Bigr)\\
\text{s.t.}\ \ & \hat s_{k+1} = \hat s_k + B a^k + \hat x_{t+k}, \quad k = 0,\dots,H-1,\\
  & 0 \le a^k \le \bar a, \quad 0 \le \hat s_{k+1} \le \bar s, \quad \hat s_0 = s_t ,
\end{aligned}
\end{equation}
where $H$ is the horizon, $k$ the stage, $\hat x_{t+k}$ the inflow forecast, $\hat s_k$ the predicted levels,
$\rho > 0$ the weight of the action cost term, $\kappa \ge 0$ the weight of a node-level cost term, and
$\bar f \in [0,1]$ a fill fraction, fixed and known. The node-level cost term pulls every node towards the same
fraction $\bar f$ of its storage and, for $\kappa > 0$ and $0 < \bar f < 1$, thereby favours a buffer at each node against both running empty and
overflowing, although a floor or ceiling can still bind.
In our runs, $\bar f$ is the network's initial fill fraction $\one^\top s_0 / \one^\top \bar s$. In contrast, with $\kappa = 0$, the executor's objective depends on the nodes only through their
regional totals, and how it spreads flow over the nodes of a region is then determined by the costs of moving it and
by the limits. We refer to one solution of~\eqref{eq:exec} as a \emph{call} of the executor. Only the first action of
each call is applied, $a_t = a^0$, and the executor is then called again at $t+1$ from the new levels.

We refer to the rows $\hat s_{k+1} \ge 0$ and $\hat s_{k+1} \le \bar s$ as the \emph{node storage limits} (floors
and ceilings). A limit on $\hat s_1$, the level reached at the end of the current step, is a limit on the \emph{first
predicted level}, while limits on $\hat s_2,\dots,\hat s_H$ are limits on \emph{later predicted levels}. %
\shnew{By eliminating the predicted levels, \eqref{eq:exec} becomes a quadratic programme in the actions, strictly convex
since $\rho > 0$, in which, after dropping terms that do not depend on the actions, the plan enters only the linear
term and no constraint depends on it
(Section~\ref{sec:estimand}). Hence, the solution is affine in the plan on any set of plans over which the active
constraints stay the same (Lemma~\ref{lem:piece} below). These sets are the pieces introduced in
Section~\ref{sec:intro}, i.e.\ the critical regions of explicit model predictive control
\sht \cite{bemporad2002explicit} with the plan as the parameter, and we label each piece by its active set.}%
{}

\paragraph{Plan.} The targets come from a single schedule $(\theta_\tau)_{\tau \ge 0}$ in absolute time, set by an
upper-level planner. Since the executor called at time $t$ reads the $H$ entries from $t$ on, consecutive calls read
overlapping parts of the schedule. In particular, the entry that the call at $t$ reads second is the one that the
call at $t+1$ reads first (Fig.~\ref{fig:windows}). We refer to $\theta^{(t)}$ as the \emph{current plan} at time
$t$%
.%
{}

\shnew{\paragraph{Observations.} The log holds the levels $s_t$, the realised inflows $x_t$ and the applied actions $a_t$,
and the forecasts $\hat x$ are the operator's own. However, the schedule is not logged. Of the schedule entries that
a window reads, the current plan is the estimand and the later entries are nuisance. We make the following
assumptions.}

\begin{assumption}[Known executor and inputs]\label{as:exec}
The executor~\eqref{eq:exec}, including $H$, $\rho$, $\kappa$, $\bar f$, $B$, $\Phi$, $\bar a$ and $\bar s$, is known,
and so are the logged levels, the realised inflows and the forecasts it used.
\end{assumption}

\shnew{In the architectures that motivate this paper, the executor and its forecasts are the operator's own, and hence
available to whoever audits the plan. However,
errors in levels or forecasts can imitate plan changes, and we do not treat them (Section~\ref{sec:discussion}).}

\begin{assumption}[Known schedule overlap, no revision]\label{as:sched}
Within a window of logged steps, every executor call reads the same schedule, as described above.
\end{assumption}

\shnew{\sht Assumption~\ref{as:sched} links the calls of a window, and Section~\ref{sec:revisions} reports what revisions of
the schedule do to the estimates.}

\begin{assumption}[Action-logging noise]\label{as:noise}
Logged actions equal the applied ones plus errors that, given the window's logged levels and inflows, the forecasts used
and the piece of each call, have mean zero, are uncorrelated
across steps and action coordinates, and have a common standard deviation $\sigma$.
\end{assumption}

Assumption~\ref{as:noise} is used only to state precision, while identification itself is a property of the
noise-free map.

\begin{assumption}[Local analysis at the true schedule]\label{as:local}
At every logged call, the true schedule has a multiplier whose positive entries belong to constraints with linearly
independent gradients, and the analysis uses such a multiplier. The analysis concerns small changes of the schedule around the true one.
\end{assumption}

\shnew{The active sets in Assumption~\ref{as:local} are those of the true schedule, and the log need not determine these
active sets (Remark~\ref{rem:logonly}), and Section~\ref{sec:estimand} treats calls at which a constraint holds with equality but
has a zero multiplier.}

\begin{problem}\label{prob:main}
Under Assumptions~\ref{as:exec}, \ref{as:sched} and~\ref{as:local}, consider the logs of $H'$ consecutive steps
starting at $t_0$, and suppose that at the true schedule the first action of each call has a single local affine map
in the plan (Section~\ref{sec:estimand} defines when this holds). Determine which linear functions of the current
plan $\theta^{(t_0)}$ the logged actions fix to first order when the later entries
$\theta_{t_0+H},\dots,\theta_{t_0+H'+H-2}$ of the schedule are unknown.
\end{problem}

\section{Identifiability analysis}\label{sec:ident}

\shnew{In this section, we first define what a window of logged actions identifies (Section~\ref{sec:estimand}) and give
the benchmark without storage limits (Section~\ref{sec:free}). We then state when one binding storage limit adds an
identified direction (Section~\ref{sec:prop}), describe a second route through node-level costs
(Section~\ref{sec:kappa}), and illustrate the mechanism on a small network (Section~\ref{sec:worked}).}

\subsection{Local identification over a window}\label{sec:estimand}

At time $t$, the executor chooses the action schedule $y_t = (a^0,\dots,a^{H-1})$ of~\eqref{eq:exec} by solving
\begin{equation}\label{eq:qp}
  \min_{y}\ \tfrac12\, y^\top Q y + (c_t + D\,\theta^{(t)})^\top y
  \quad\text{s.t.}\quad C y \le d_t ,
\end{equation}
where $\theta^{(t)} = (\theta_t,\dots,\theta_{t+H-1}) \in \mathbb{R}^{HR}$ is the part of the plan it reads, $Q \succ 0$,
$C$ and $D$ are fixed by the network, the horizon and the costs, and $c_t$, $d_t$ collect the logged levels and the
inflow forecasts (Section~\ref{sec:setup}). The target enters the linear term since expanding
$\|\Phi\hat s_{k+1} - \theta_{t+k}\|^2$ gives a term $-2\theta_{t+k}^\top\Phi\hat s_{k+1}$, which is linear in the
actions.

\begin{lemma}[{Local affine solution, cf.\ \cite[Theorem~2]{bemporad2002explicit}}]\label{lem:piece}
Let $A$ index the rows of $C$ that are active at the solution of~\eqref{eq:qp}, with $C_A$ of full row rank, and
suppose that strict complementarity holds (every active row has a positive multiplier). Then, with the logged levels and forecasts held fixed, the active set stays
$A$ for nearby plans and the solution is affine in the plan, with Jacobian
\begin{equation}\label{eq:jac}
  J_A = -T_A D, \qquad T_A = Z (Z^\top Q Z)^{-1} Z^\top ,
\end{equation}
where the columns of $Z$ form a basis of $\ker C_A$.
\end{lemma}

The active rows pin some combinations of the actions, and a plan change moves the solution only in the
directions they leave free. The matrix $T_A$ is the inverse of the Hessian $Q$ projected onto these free directions, i.e.\ onto $\ker C_A$, and it
maps the row space of $C_A$ to zero.
In other words, if the coefficient of the linear term in~\eqref{eq:qp} changes by $g$ and the active rows are kept at
equality, the solution moves by $-T_A g$. Since a plan change $\delta\theta$ changes that coefficient by
$D\,\delta\theta$, the solution then moves by $J_A\,\delta\theta = -T_A D\,\delta\theta$. Note that $J_A$ depends only on the active set, and not on where in its piece the data
lie. Letting $O$ denote the matrix that selects the first action $a_t$ from $y_t$, a small plan change moves the
logged action by $\delta a_t = O J_{A_t}\, \delta\theta^{(t)}$, where $A_t$ is the active set of the call at
\sht time~$t$. We refer to $\rank(O J_{A_t})$ as the \emph{step rank} of that call.

A window holds the logged steps $t_0,\dots,t_0+H'-1$, and its plan entries are
$\vartheta = (\theta_{t_0},\dots,\theta_{t_0+H'+H-2})$, where $E_j$ selects the block $\theta^{(t_0+j)}$ that the call at
$t_0+j$ reads (Assumption~\ref{as:sched}, Fig.~\ref{fig:windows}). The estimand is the current plan
$\theta^{(t_0)} = E_0\vartheta$, of dimension $d_u = HR$, while the later entries $\theta_{t_0+H},\dots,\theta_{t_0+H'+H-2}$
are nuisance. On the active sets $A_j := A_{t_0+j}$ of the true schedule, the window's action map is
\begin{equation}\label{eq:window}
  \delta a = M\,\delta\vartheta, \qquad
  M = \begin{bmatrix} O J_{A_0} E_0 \\ \vdots \\ O J_{A_{H'-1}} E_{H'-1} \end{bmatrix}.
\end{equation}
Each block is evaluated at its call's logged level and forecasts, although a plan change could in principle also change
the levels of later calls. This causes no difficulty for the plan changes that matter below, namely those that leave
every logged action unchanged, since by the network dynamics~\eqref{eq:dyn} such a change also leaves every later
level unchanged.

\begin{definition}[Locally identified directions]\label{def:ident}
A linear functional $w^\top\theta^{(t_0)}$ of the current plan, i.e.\ a linear combination of its entries, is \emph{locally identified} by the window if
$w^\top E_0\,\delta\vartheta = 0$ for every $\delta\vartheta \in \ker M$. The identified functionals form the subspace
$(E_0\ker M)^\perp$, of dimension
\begin{equation}\label{eq:dex}
  \dex = d_u - \dim(E_0 \ker M).
\end{equation}
The full current plan is locally identified if $\dex = d_u$, that is, if $\ker M \subseteq \ker E_0$.
\end{definition}

Intuitively, a change of the window's plan entries that leaves every logged action unchanged, to first order, is
invisible, and the later entries are free to take part in it. A functional of the current plan is then identified when
no invisible change moves it. \shnew{For example, in the two-node network of
Section~\ref{sec:worked}, the first action on day 10, in the run with the day-11 target raised to 13.75, identifies one
\sht weighted sum of the current and the next target, while a change of the two targets in the opposite proportion is invisible.}
\shnew{\begin{remark}[Identifiability from the log alone]\label{rem:logonly}
Problem~\ref{prob:main} is posed at the true schedule, as local identifiability usually is, and the log alone need not
determine the active sets. Supplement~A.6 gives a one-node example in which two plans produce the same logged action
and the same next level, but lie on pieces whose first actions identify different combinations of the plan. An auditor
with the log, the executor and the forecasts can compute the answer for every active set consistent with the log, but
the log alone does not determine which one applies, even when actions are logged without error.
\end{remark}}

Note that extending a window by one step at its end never lowers $\dex$, since every invisible change of the longer
window restricts to an invisible change of the shorter one. However, the condition of Definition~\ref{def:ident} is
evaluated on the pieces of the true schedule (Assumption~\ref{as:local}), and therefore says nothing about plans that
lie in other pieces. Indeed, Section~\ref{sec:worked} shows a finite change that crosses into another piece and leaves every logged action unchanged up to rounding.

\shnew{Our full-plan condition is an instance of partial uniqueness \cite{yoshikawa1975partial}, i.e.\ the property
of a linear equation with many solutions that all its solutions agree on given linear functions, applied to a window
map that changes with the executor's active constraints. Moreover, $\dex$ is the number of linearly independent functions of an initial state that a finite window of outputs reveals despite unknown inputs
\cite[Theorem~1]{sundaram2007delayed}, with the current plan as the initial state and the new schedule entries as the
inputs. However, Sundaram and Hadjicostis state this count for time-invariant systems, whereas here the window map
changes from step to step with the executor's pieces.}

\shnew{\paragraph{Degenerate calls and complete windows.} Lemma~\ref{lem:piece} requires strict complementarity, which
fails at a call where a constraint holds with equality but has a zero multiplier, and such a call need not have a
single local map. We check these calls with an exact computation (Supplement~A.1), and say that we \emph{certify} a
property of a call when this computation proves it. A call is \emph{inert} if every piece whose closure contains the
true schedule gives the same first-action map on its feasible plan directions, in which case it enters $M$ with the
rows held at equality on any such piece whose interior is nonempty, and \emph{switching} if these maps differ. A call that we can
certify neither as inert nor as switching is \emph{uncertified}. We then say that a window is \emph{complete} if each of its calls either
satisfies strict complementarity or is certified inert, in which case its count $\dex$ is exact. For a window with
uncertified calls, our computation gives a lower bound on $\dex$ (Supplement~A.1). Every precision we report comes
from a complete window, and no call in the experiments of Section~\ref{sec:evidence} was certified switching.}

\paragraph{Precision.} Definition~\ref{def:ident} says whether a direction of the current plan is determined by the
window, but not how precisely, which matters as soon as the logged actions carry noise. In order to quantify it, we
order the window's plan entries $\vartheta$ as (current plan, later entries) and split $M = [M_c\ M_n]$ accordingly,
so that a plan change moves the logged actions by $M_c\,\delta\theta + M_n\,\delta\eta$, where $\delta\theta$ is the
change of the current plan and $\delta\eta$ that of the later entries. Since the later entries are unknown, any part
of $M_c\,\delta\theta$ that lies in $\col M_n$ can equally be produced by a change of the later entries, and
therefore carries no information about the current plan. Removing that part with $P_n$, the orthogonal projector onto
$\col M_n$, leaves $(I - P_n) M_c\,\delta\theta$, and its squared norm defines the matrix
\begin{equation}\label{eq:profiled}
  F = M_c^\top (I - P_n) M_c ,
\end{equation}
where dependent columns of $M_n$ are allowed. The kernel of $F$ holds the current-plan changes whose effect on the
actions can be produced by the later entries, i.e.\ $\{\delta\theta : M_c\,\delta\theta \in \col M_n\} = E_0\ker M$,
\sht and therefore $\rank F = \dex$. {}

\shnew{Under Assumption~\ref{as:noise}, and with the affine offset of each call's local map known, $F$ also gives the
precision of the best linear unbiased estimate (BLUE). If $F$ has full rank, the least-squares estimate of the current
plan, with the later entries estimated along with it, is the BLUE, its covariance is $\sigma^2 F^{-1}$, and we use the
BLUE as a benchmark in Section~\ref{sec:estimator}. More generally, for a unit eigenvector $v_i$ of $F$ with eigenvalue $\lambda_i > 0$, the
BLUE of $v_i^\top\theta^{(t_0)}$ has standard error $\sigma/\sqrt{\lambda_i}$, given the true local maps. We refer to
$g_i = \sqrt{\lambda_i}$ as the \emph{strength} of direction $v_i$, i.e.\ the change in the logged actions, after
removing what the later entries can imitate, per unit change of the current plan along $v_i$.}

\shnew{Since the strength depends on the scales of the actions and of the targets, we express the noise relative to the
median edge capacity $\bar c$, i.e.\ the median entry of $\bar a$, and the standard error relative to the
\emph{reference total} of a region, i.e.\ its total level $(\Phi s_0)_r$ at time 0, the first logged step, with
$\bar r$ the median over regions. The \emph{precision ratio} of direction $v_i$ is then
$g_i\bar r/\bar c = (\sigma/\bar c)/((\sigma/g_i)/\bar r)$, which does not depend on $\sigma$, and we say that a
direction with a precision ratio of at least one is \emph{noise-aware} identified. For example, at an action noise of
1\% of the median edge capacity, the level behind every noise-aware count in this paper, such a direction has a
standard error of at most 1\% of the median reference total.}

\shnew{\begin{remark}[Scope of the noise-aware count]\label{rem:noise}
The threshold gives a scale for comparing directions rather than a confidence guarantee, and the directions we count
are combinations of targets, which need not coincide with individual targets. Moreover, the count uses only the
information in the logged actions, given the executor's known inputs and the true local maps, which we refer to as
\sht the \emph{action channel}. It therefore takes the executor's inputs as exact, but uses none of the information that
the flow balance adds when they are (Section~\ref{sec:discussion}).
\end{remark}}

\subsection{Without storage limits}\label{sec:free}

We first describe what a call and a window reveal when no node storage limit binds, which serves as the benchmark
for the effect of a binding limit in Section~\ref{sec:prop}. We refer to an edge as \emph{free} at stage $k$ of the
horizon if neither of its capacity bounds on $a^k$ is held on the piece considered, and let $B_{\mathrm{free}}$ hold the columns of $B$ for the edges that are
free at stage 0.

\begin{lemma}[One call without storage limits]\label{lem:free}
Let $\kappa = 0$, and let $A$ be the active set of a piece on which no node storage limit is active at any stage of the
horizon. Then $\rank(O J_A) \le \rank(\Phi B_{\mathrm{free}}) \le R$.
\end{lemma}

The proof is in Supplement~C. Physically, a transfer between two nodes of one region moves no regional total, so at $\kappa = 0$ it does not change the tracking cost, and the executor does not change it when the plan changes. Therefore, the first action can respond to the plan only through the
regional totals it moves, of which there are $R$. Since the current plan has $d_u = HR$ entries, one call identifies at
most a fraction $1/H$ of it. {}

A window, in turn, adds the responses of later calls. Without storage limits, however, these responses add nothing
about the current plan, since each later call reads one schedule entry that no earlier call has read, and a change of
that entry can offset any change of the call's first action, as the following result shows.

\begin{proposition}[Windows without storage limits]\label{prop:nostorage}
Let $\kappa = 0$, and suppose that every call of the window responds to the plan through $O J_{A_j}$ for a set $A_j$
of held rows that contains no node storage row, while the held capacity bounds may differ from call to call. Then
$E_0 \ker M = \ker(O J_{A_0})$, and therefore $\dex = \rank(O J_{A_0}) \le R$, whatever the horizon $H$ and the
window length $H'$. In particular, for $H \ge 2$, no such window identifies the full current plan.
\end{proposition}

The proof is in \apx{app:nostorage}{B.3}. In plain terms, only the first call provides information about the
current plan, since any change of the current plan that leaves the first action unchanged can be extended, one call
at a time, by a change of each later call's newest entry that keeps that call's action unchanged. The proposition
therefore predicts that, at $\kappa = 0$, no window identifies the full current plan once the storage limits are removed, which is what
we find empirically in Section~\ref{sec:drivers}. %
\shnew{With a two-step horizon, $\kappa = 0$ and every call of the window on pieces with the same held rows (for an inert call, those of an incident piece with nonempty interior), which include
the same capacity bounds and no storage row, some of the hidden changes form a chain. If the
current target moves by an eigenvector $v$ of $G G^\top$, with eigenvalue $\nu$ and $G = \Phi B_2$, where $B_2$ holds
the columns of $B$ for the edges that are free at stage 1, and each later entry moves by $\zeta = -(1+\nu/\rho)$ times
the previous one, every logged action of the window stays unchanged to first order (Supplement~C states and proves this). Hence, a bound on the last entry shrinks the hidden change of the current
target only at the rate $\rho/(\rho+\nu)$ per step (not at all for $\nu = 0$), and never removes it.}%
{}

\subsection{One binding storage limit}\label{sec:prop}

We now ask when one binding node storage limit adds an identified direction, by comparing two sets of held
constraints that differ only by that limit. To that end, we fix one call and drop the index $t$. For any set $A$ of
rows of $C$ with $C_A$ of full row rank, we define $T_A$ and $J_A$ by~\eqref{eq:jac}. This is the sensitivity with the
rows in $A$ held at equality.
When the rows in $A$ are those held on a piece that the executor actually reaches, $J_A$ is that piece's Jacobian
(further tight rows with zero multipliers may be present, as in Section~\ref{sec:worked}). Let a node storage row $h$ (written as a column vector, $h^\top y \le d_h$, with $d_h$ the corresponding entry of $d_t$) be added to a
set $A^-$ of held rows, with $h$ not in the row space of $C_{A^-}$, and write $A = A^- \cup \{h\}$, $T = T_{A^-}$,
$J = J_{A^-}$.

The following lemma gives the effect of the added row on the sensitivity.

\begin{lemma}[Adding one held row]\label{lem:update}
$h^\top T h > 0$, and
$T_A = T - T h\,(h^\top T h)^{-1} h^\top T$, so that $J_A = J - T h\,(h^\top T h)^{-1} h^\top J$.
\end{lemma}

\shnew{The lemma is the update of the projected inverse Hessian when one constraint joins the active set
\cite[Section~16.5]{nocedal2006numerical}, and \apx{app:prop}{B.1} gives a short proof. With the rows of $A^-$
held, a unit push on the limited quantity $h^\top y$ (the limited level, with a minus sign for a floor), i.e.\ adding
$-h^\top y$ to the objective, moves the action schedule by $T h$, and $h^\top T h > 0$ is how much it moves the limited quantity itself. Holding the limit as
well subtracts the multiple of $T h$ that keeps $h^\top y$ fixed. Hence, adding the limit changes the response of the
schedule to the plan by a term of rank at most one, and two quantities determine how this term moves the first
action.}%
{} First, its \emph{plan sensitivity} $q = h^\top J$ is how a
plan change would move the limited level (with a minus sign for a floor) if the limit did not bind. Second, its \emph{correction pattern} $p = O T h$ is the first-action part of the executor's re-optimised schedule per
unit push on the limited level, so that, as the following expression shows, the binding limit changes the first
action's response to the plan by a multiple of $p$. By Lemma~\ref{lem:update},
\begin{equation}\label{eq:rankone}
  O J_A\,\delta\theta = O J\,\delta\theta - p\,\frac{q\,\delta\theta}{h^\top T h}.
\end{equation}

\begin{proposition}\label{prop:one}
$\rank(O J_A) - \rank(O J) \in \{-1, 0, +1\}$. It equals $+1$ if and only if
\begin{enumerate}
  \item[(i)] $p \notin \col(O J)$: the limit corrects the first action in a pattern that no plan change produces
  without it; and
  \item[(ii)] $q \notin \row(O J)$: some plan change with $O J\,\delta\theta = 0$ has $q\,\delta\theta \neq 0$, that is,
  a plan change invisible in the first action would move the limited level.
\end{enumerate}
It equals $-1$ if and only if both (i) and (ii) fail and $q x = h^\top T h$ for an $x$ with $O J x = p$ (the
Cline--Funderlic condition \cite[Corollary~2.1]{cline1979rank}). Otherwise it is $0$.
\end{proposition}

The proof is in \apx{app:prop}{B.1}. 
When (i) and (ii) hold, the change that was invisible in the first action now appears in it as a multiple of $p$. In contrast, if (i) fails, the correction lies in the column space of $O J$, and if (ii) fails, $q$ lies in its row space. A binding limit can
therefore also lower the step rank, but only when both its correction pattern and its plan sensitivity were already
visible. Note also that, at an unchanged step rank, the combinations that the first action identifies can still differ
between the two pieces. The classification is the rank-one result of Cline and Funderlic \cite{cline1979rank}, and, as for
Lemma~\ref{lem:update}, our contribution lies in its interpretation for a target observed through the first action.

Note that the proposition compares two pieces with every other held row fixed, and does not say that the
executor visits both pieces. Section~\ref{sec:worked} gives a case where it does.

For a window, let the limit bind at the call at $t_0+j$ with every other piece fixed. For this comparison, we let $M$
be the window map with the limit released at that call, i.e.\ with block $j$ equal to $O J E_j$, where
$J = J_{A^-}$, and we let $M_A$ be $M$ with block $j$ replaced by $O J_A E_j$.

\begin{corollary}[Window]\label{cor:window}
If (i) holds at $t_0+j$, then $\ker M_A = \ker M \cap \ker(q E_j)$, so the limit never lowers $\dex$. It raises
$\dex$ by exactly one if and only if
\begin{enumerate}
  \item[(ii$'$)] $q E_j$ does not vanish on $\ker M$: some window plan change invisible in all logged actions would move
  the limited level; and
  \item[(iii)] $q E_j$ vanishes on $\ker M \cap \ker E_0$: no invisible change of later entries alone moves it.
\end{enumerate}
Otherwise $\dex$ is unchanged.
\end{corollary}

The proof is in \apx{app:prop}{B.1}. In plain terms, under (i) and with the limit released, the limit adds a current-plan direction when some plan change
that is invisible in every logged action moves the limited level, and no invisible change of the later entries alone moves it. Without condition (i), however, the corollary does not apply. The limit can then lower $\dex$, since the call can
lose rank and the window can lose directions, but it can also raise $\dex$ at an unchanged step rank, by changing
which combination the call identifies so that the later entries can no longer imitate it. %
\shnew{\sht Supplement~A.6 gives a two-call example.}%
{}

\begin{remark}[Limits on the first predicted level]\label{rem:today}
If the limited quantity depends on the first action only, as the first predicted level $\hat s_1$ does, then the
constrained quantity $h^\top y$ is a combination of the first action's entries, $h = O^\top g$ for some $g$, and $q = g^\top O J \in \row(O J)$. Then
$O J_A = \bigl(I - p\,g^\top/(h^\top T h)\bigr) O J$, so $\row(O J_A) \subseteq \row(O J)$: such a limit never raises
the step rank, and replacing that call's block of $M$ cannot add an identified window functional. It can, however, lower the step rank (Supplement~A.4 gives an example in the network of Section~\ref{sec:worked}). Therefore, within this fixed-row comparison, only limits on later predicted levels can add a direction. The
proof is in \apx{app:prop}{B.1}.
\end{remark}

\subsection{A second route: node-level costs}\label{sec:kappa}

Lemma~\ref{lem:free} relies on the executor's objective depending on the nodes only through regional totals. Its
proof (Supplement~C) shows that, at $\kappa = 0$ and with no node storage limit active, the response of the first
action to the plan is zero on the edges whose capacity bounds are held, and on the free edges it lies in
$\col(B_{\mathrm{free}}^\top\Phi^\top)$. In plain terms, the first action can then respond
only through $R$ edge-flow patterns, one per region, each of which moves every free edge in proportion to its effect
on that region's total, so that a transfer between two nodes of one region never takes part in the response. A
node-level cost term ($\kappa > 0$ in~\eqref{eq:exec}) adds a term that, once the predicted levels are eliminated,
couples the actions on different edges in the Hessian of~\eqref{eq:qp}. As a consequence, the first action can respond
to the plan outside $\col(B_{\mathrm{free}}^\top\Phi^\top)$, i.e.\ with a component that leaves every regional total
unchanged, such as a transfer inside a region, even with no limit binding. \shnew{For example, in the two-node network of Section~\ref{sec:worked}
($H = 2$, $\rho = 0.01$), at a call on which no constraint is active, }$\kappa = 3\times10^{-4}$ makes the transfer respond to both targets and raises the step rank
from 1 to 2. Node-level costs thus offer a second route to the effect of storage limits, since in both cases the
executor's split of flow across the nodes of a region can come to depend on later targets. However, neither guarantees
a gain, and whether a window identifies a direction is still decided by the condition of Definition~\ref{def:ident}.
Moreover, in one call the directions that a node-level cost adds can be weak, i.e.\ identified exactly but not
precisely, while the weakest identified directions can be much stronger in longer windows, as the comparison in
Section~\ref{sec:drivers} shows.

\shnew{\label{sec:windows}More generally, a window helps in two ways. First, a target near the end of the first call's
current plan becomes the first target of a later call, to which the executor can respond strongly. Second, later
calls constrain changes of later entries that would otherwise imitate changes of the current plan, whereas $k$
repetitions of the same weak response, on the same plan entries and with independent noise, multiply the
matrix~\eqref{eq:profiled} by $k$, and hence its strength only by $\sqrt{k}$.}

\subsection{A two-node example}\label{sec:worked}

\shnew{In the following example, the executor visits both pieces of Proposition~\ref{prop:one} from the same start, and
the gain remains when all later plan entries are unknown. Here, as in Section~\ref{sec:evidence}, a time step is a
day.}

\shnew{Consider a region of two nodes. Node~0 receives one unit a day and can transfer to node~1, which
drains out of the network. The executor has $H = 2$, $\rho = 0.01$ and $\kappa = 0$, each edge has capacity 5 and each
node storage capacity 20, the target is 13 every day, the start is $s_0 = (1.5, 11.5)$, and forecasts are exact. With
the regional total held near 13, node~1 runs down by about a unit a day, and on day~10 its predicted level at the end
of the horizon reaches its floor for the first time, so that the executor moves 0.244 to node~1 that day. We refer to
this run as the \emph{original run}, and to the piece on which node~1's floor is held as the \emph{floor piece}. In a
\emph{comparison run}, we raise only the day-11 target, from 13 to 13.75. Since no call before day~10 reads it, days
0--9 are identical in the two runs, but on day~10 the comparison run stays on the \emph{free piece}, on which no node
storage limit is held (the two pieces meet at a day-11 target of about 13.495). Table~\ref{tab:pieces} gives the
first-action maps of both pieces.}

\begin{table}[t]
\centering
\caption{First-action maps of the worked case (exact maps, shown rounded). Rows: the day's transfer and drain.
Columns: the current and the next target (action units per plan unit). Rows in parentheses are tight with a zero
multiplier.}
\label{tab:pieces}
\small
\begin{tabular}{@{}p{0.17\linewidth}p{0.3\linewidth}cc@{}}
\toprule
Piece & Rows held (tight, zero multiplier) & $O J$ & Rank \\
\midrule
Free & none (both transfer lower bounds) &
$\begin{bmatrix} 0 & 0 \\ -0.9805 & -0.0097 \end{bmatrix}$ & 1 \\[8pt]
Floor & node~1's end-of-horizon floor (none) &
$\begin{bmatrix} -0.0048 & -0.4927 \\ -0.9805 & -0.0097 \end{bmatrix}$ & 2 \\
\bottomrule
\end{tabular}
\end{table}

\shnew{On the free piece, the transfer row is zero, since a transfer inside the region moves no regional total and, at
$\kappa = 0$, the executor does not use it unless a limit forces it, and the drain determines one combination of the two targets, $101\,\theta_{10} + \theta_{11}$, while the change $(1, -101)$
is invisible (the chain of Section~\ref{sec:free} with $\nu = 1$). In contrast, with the floor binding, node~1 must
receive enough flow over the two days of the horizon to keep draining, and the action cost spreads that transfer over
both days, so that the day-10 transfer responds to the day-11 target, by $-0.49$ per unit. In the terms of
Proposition~\ref{prop:one}, the floor's correction pattern moves the transfer, which the free piece never does, so (i)
holds. Moreover, the floor's plan sensitivity is $q \approx (-0.0097, -0.990)$, so, with the floor released, the invisible change
moves the limited quantity, with $q\,(1,-101)^\top = 100$, so (ii) holds and the step rank rises from 1 to 2. On the free piece, both transfer lower
bounds are tight with zero multipliers, and the call is certified inert (Section~\ref{sec:estimand}).}

Consider now windows that end on day~10, so that they start on day $t_0 = 11 - H'$, of $H' = 1$, 2, 3 and 10 days, with
every later plan entry free. In the comparison run, each window identifies one combination,
$101\,\theta_{t_0} + \theta_{t_0+1}$. In the original run, however, where the floor binds on day~10, the rank of the
window map $M$ rises by one and each window identifies the whole current plan (Supplement~A.3 gives the strengths of
both directions for each window). To see why, note that on day~10 the two actions fix, to first order, both the
day-10 and the day-11 target, and that each earlier drain fixes $101\,\theta_t + \theta_{t+1}$, so that, working
backwards from day~10, every earlier target of the window is fixed as well. For a hypothetical action-logging noise of 1\% of capacity ($\sigma = 0.05$; the run itself is noise-free),
the calculated standard error of the weaker direction is 0.10 at $H' = 1$ and 0.051 at $H' = 2$, 3 and 10, below the
noise-aware threshold of 0.13 (1\% of the regional reference total).{}

\shnew{\sht A day on which the action does not respond to small plan changes can, however, prevent the gain
(Supplement~A.3).}

\shnew{Lastly, the result is local. In the comparison run, raising the day-11 target by 0.75 and lowering the day-10
target by 0.495, with earlier entries moving by at most 0.005, crosses into another piece and reproduces every logged
action up to rounding, whereas, with every later entry bounded by one plan unit, the fixed-piece bound on an
invisible change of the day-10 target is only about 0.0099 in the two-day window (Supplement~A.3). All maps and
counts in this section are exact.}

\section{Numerical study in synthetic networks}\label{sec:evidence}

\shnew{Section~\ref{sec:ident} shows that a binding storage limit can add an identified direction, but not how often
windows identify the full current plan in networks with many nodes and many limits. In this section, we measure this
in synthetic networks, and Supplement~G gives the further results that support each finding.}

\subsection{Networks and measures}\label{sec:prevalence}

\paragraph{Networks and episodes.} Each network has $n = 12$ or $24$ nodes, of which about 30\% carry an outlet edge (four
at 12 nodes, seven at 24).
A random in-tree gives every node a directed path to an outlet, and further edges are then added at random, so that
the mean degree, i.e.\ twice the number of internal edges divided by the number of nodes, is about five at both sizes, while capacities, initial levels and inflows are drawn at random
(Supplement~F gives the distributions and seeds). The nodes are then split at random into $R$ regions of equal size,
with $R = n$ (one node per region), $R = n/2$ and $R = n/3$. We refer to a network size and number of regions as a
\emph{configuration}, and generate eight networks of each size. Each network carries three plan types, namely constant
targets, a step in every region's target on a random day, and an event response, in which the regions hit by an
inflow event lower their targets around the event (Supplement~F gives the plan
parameters). Every episode has one such event, in which the mean inflow and its noise at
two random nodes double for four days, and the forecasts include it. Episodes last $T = 30$ days, with $H = 3$,
$\rho = 0.01$ and $\kappa = 0$ unless stated otherwise. Note that the episodes carry no action-logging noise, and the
1\% noise below is the hypothetical level at which we compute precision.

\paragraph{Windows and measures.} A window covers $H' = 10$ consecutive days and starts on one of days 0 to 20, which
gives 504 windows per configuration (eight networks, three plan types, 21 starts), and the current plan has
$d_u = 3R$ entries. For every complete window (Section~\ref{sec:estimand}), we compute $\dex$ exactly, with all ranks,
pieces and kernels in exact rational arithmetic, since floating-point ranks are unreliable for these matrices
(Supplement~A.2), and count the noise-aware
directions at 1\% action noise. We then report the share of complete windows that identify the full current plan
($\dex = d_u$), which we refer to as the \emph{full-plan share}, both exactly and at the noise-aware threshold. Shares
pool windows, and since the windows of one network are closely related, we report the spread across the eight
networks rather than standard errors.

\subsection{Full-plan identification and its precision}\label{sec:share}

With two or three nodes per region, ten logged days identify the full current plan in about half to two thirds of the
complete windows, whereas with one node per region they never do (Table~\ref{tab:prevalence} and Supplement~G.1). In each window
that identifies the full plan, every combination of the current plan is therefore fixed by the logged actions, to
first order and given the pieces of the true schedule. However, as Remark~\ref{rem:logonly} shows, the log need not
determine these pieces, and an audit must therefore also account for them (Section~\ref{sec:discussion}). More precisely, the exact full-plan share is 52--70\% across the four configurations
with several nodes per region, and 46--67\% at the noise-aware threshold. However, the spread across networks is wide,
from 27\% to 82\% at the noise-aware threshold, %
\shnew{and the shares also depend on how the targets of the different partitions of a network are drawn
(Supplement~G.1).}%
{} With one node per region, in contrast, windows still identify some
directions, but no complete window identifies all of them (at 24 nodes, a median of 23 identified directions out of the 72 entries of the current plan).

\begin{widetable}
\centering
\caption{Full-plan share of complete ten-day windows ($\rho = 0.01$, $\kappa = 0$, $H = 3$). Noise-aware: all $d_u$
directions meet the threshold of Section~\ref{sec:estimand}, with the range across the eight networks in brackets.
Last column: the exact share before and after re-solving every logged call without node storage limits, on the windows
that are complete in both. At 24 nodes, the windows that are not complete have a lower bound on $\dex$
(Section~\ref{sec:estimand}), which proves 32 of them full with eight regions and leaves 16 open, and leaves 21 open
with 12 regions. Over all 504 windows, the full-plan share is therefore 70.0\% if none of the open windows identifies
the full plan and 73.2\% if all do with eight regions, and 49.4\% and 53.6\% with 12 regions.}
\label{tab:prevalence}
\small
\begin{tabular}{@{}ccccc@{}}
\toprule
Nodes / regions & Complete windows & Exact & Noise-aware & Limits removed \\
\midrule
12 / 6  & 504 of 504 & 0.55 & 0.53 (0.30--0.70) & $0.55 \to 0.00$ \\
12 / 4  & 504 of 504 & 0.64 & 0.62 (0.46--0.75) & $0.65 \to 0.00$ \\
24 / 12 & 483 of 504 & 0.52 & 0.46 (0.27--0.75) & $0.53 \to 0.00$ \\
24 / 8  & 456 of 504 & 0.70 & 0.67 (0.44--0.82) & $0.73 \to 0.00$ \\
\bottomrule
\end{tabular}
\end{widetable}

Most identified directions are also precise. With 12 nodes and two or three nodes per region, every identified
direction has a precision ratio of at least one in 91--95\% of the complete windows that identify at least one
direction, at every tested $\kappa$, although a ratio of at least three is reached less often (58\% of windows with
four regions and 11\% with six, at $\kappa = 0$). Supplement~G.1 gives the figures at 24 nodes. Note that these are
precisions of the action channel only (Remark~\ref{rem:noise}).

\subsection{Dependence on storage limits and node-level costs}\label{sec:drivers}

Without node-level costs, full-plan identification depends on the storage limits. In order to check this, we re-solve
every logged call without the node storage limits, at the logged levels and forecasts and the true schedule, which is
a counterfactual at each call rather than a new episode. Then, in every configuration with several nodes per region,
no window that is complete in both solves identifies the full plan (Table~\ref{tab:prevalence}, last column).

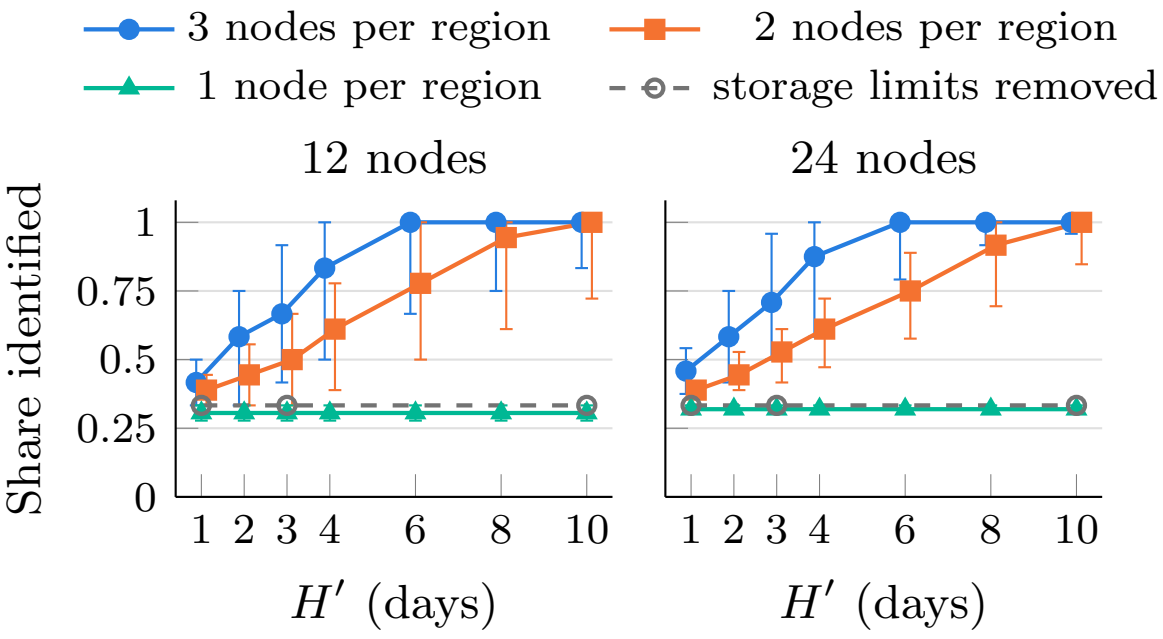
\begin{figure}[t]
\centering
\begin{tikzpicture}
\begin{groupplot}[group style={group size=2 by 1,horizontal sep=0.35cm},
  width=0.53\linewidth,height=0.42\linewidth,ymin=0,ymax=1.08,xmin=0.4,xmax=10.6,xtick={1,2,3,4,6,8,10},
  ytick={0,0.25,0.5,0.75,1},yticklabels={0,0.25,0.5,0.75,1},xlabel={\lenxlabel},
  tick label style={font=\scriptsize},label style={font=\footnotesize},title style={font=\footnotesize,yshift=-1ex},
  axis lines*=left,ymajorgrids,grid style={black!12},legend style={font=\scriptsize,draw=none,legend columns=2,
  /tikz/every even column/.append style={column sep=0.3cm}}]
\nextgroupplot[title={12 nodes},legend style={at={(1.03,\leglift)},anchor=south},ylabel={\lenylabel}]
\addplot+[srsA,thick,mark=*,mark size=1.6pt,mark options={solid,fill=srsA},error bars/.cd,y dir=both,y explicit,error bar style={srsA,thin},error mark options={rotate=90,mark size=1.2pt,srsA}]
  coordinates {(0.88,0.4167) += (0,0.0833) -= (0,0.0834) (1.88,0.5833) += (0,0.1667) -= (0,0.2500) (2.88,0.6667) += (0,0.2500) -= (0,0.2500) (3.88,0.8333) += (0,0.1667) -= (0,0.3333) (5.88,1.0000) += (0,0.0000) -= (0,0.3333) (7.88,1.0000) += (0,0.0000) -= (0,0.2500) (9.88,1.0000) += (0,0.0000) -= (0,0.1667)};
\addplot+[srsB,thick,mark=square*,mark size=1.6pt,mark options={solid,fill=srsB},error bars/.cd,y dir=both,y explicit,error bar style={srsB,thin},error mark options={rotate=90,mark size=1.2pt,srsB}]
  coordinates {(1.12,0.3889) += (0,0.0555) -= (0,0.0556) (2.12,0.4444) += (0,0.1112) -= (0,0.1111) (3.12,0.5000) += (0,0.1667) -= (0,0.1667) (4.12,0.6111) += (0,0.1667) -= (0,0.2222) (6.12,0.7778) += (0,0.2222) -= (0,0.2778) (8.12,0.9444) += (0,0.0556) -= (0,0.3333) (10.12,1.0000) += (0,0.0000) -= (0,0.2778)};
\addplot+[srsC,thick,mark=triangle*,mark size=1.6pt,mark options={solid,fill=srsC},error bars/.cd,y dir=both,y explicit,error bar style={srsC,thin},error mark options={rotate=90,mark size=1.2pt,srsC}]
  coordinates {(1,0.3056) += (0,0.0277) -= (0,0.0278) (2,0.3056) += (0,0.0277) -= (0,0.0278) (3,0.3056) += (0,0.0277) -= (0,0.0278) (4,0.3056) += (0,0.0277) -= (0,0.0278) (6,0.3056) += (0,0.0277) -= (0,0.0278) (8,0.3056) += (0,0.0277) -= (0,0.0278) (10,0.3056) += (0,0.0277) -= (0,0.0278)};
\addplot+[black!55,thick,dashed,mark=o,mark size=1.6pt,mark options={solid}] coordinates {(1,0.3333) (3,0.3333) (10,0.3333)};
\legend{3 nodes per region,2 nodes per region,1 node per region,storage limits removed}
\nextgroupplot[title={24 nodes},yticklabels={}]
\addplot+[srsA,thick,mark=*,mark size=1.6pt,mark options={solid,fill=srsA},error bars/.cd,y dir=both,y explicit,error bar style={srsA,thin},error mark options={rotate=90,mark size=1.2pt,srsA}]
  coordinates {(0.88,0.4583) += (0,0.0834) -= (0,0.0833) (1.88,0.5833) += (0,0.1667) -= (0,0.1666) (2.88,0.7083) += (0,0.2500) -= (0,0.2083) (3.88,0.8750) += (0,0.1250) -= (0,0.2917) (5.88,1.0000) += (0,0.0000) -= (0,0.2083) (7.88,1.0000) += (0,0.0000) -= (0,0.0833) (9.88,1.0000) += (0,0.0000) -= (0,0.0417)};
\addplot+[srsB,thick,mark=square*,mark size=1.6pt,mark options={solid,fill=srsB},error bars/.cd,y dir=both,y explicit,error bar style={srsB,thin},error mark options={rotate=90,mark size=1.2pt,srsB}]
  coordinates {(1.12,0.3889) += (0,0.0278) -= (0,0.0278) (2.12,0.4444) += (0,0.0834) -= (0,0.0555) (3.12,0.5278) += (0,0.0833) -= (0,0.1111) (4.12,0.6111) += (0,0.1111) -= (0,0.1389) (6.12,0.7500) += (0,0.1389) -= (0,0.1736) (8.12,0.9167) += (0,0.0833) -= (0,0.2223) (10.12,1.0000) += (0,0.0000) -= (0,0.1528)};
\addplot+[srsC,thick,mark=triangle*,mark size=1.6pt,mark options={solid,fill=srsC},error bars/.cd,y dir=both,y explicit,error bar style={srsC,thin},error mark options={rotate=90,mark size=1.2pt,srsC}]
  coordinates {(1,0.3194) += (0,0.0139) -= (0,0.0138) (2,0.3194) += (0,0.0139) -= (0,0.0138) (3,0.3194) += (0,0.0139) -= (0,0.0138) (4,0.3194) += (0,0.0139) -= (0,0.0138) (6,0.3194) += (0,0.0139) -= (0,0.0138) (8,0.3194) += (0,0.0139) -= (0,0.0138) (10,0.3194) += (0,0.0139) -= (0,0.0138)};
\addplot+[black!55,thick,dashed,mark=o,mark size=1.6pt,mark options={solid}] coordinates {(1,0.3333) (3,0.3333) (10,0.3333)};
\end{groupplot}
\end{tikzpicture}
\caption{Share of the current plan identified, $\dex/d_u$, against window length ($\rho = 0.01$, $\kappa = 0$, $H = 3$):
median over the complete windows of each length (solid lines: 456 to 504 per configuration and length), with bars from
the first to the third quartile. Dashed: the windows of the configurations with several nodes per region that are
complete both as logged and after every logged call is re-solved without node storage limits ($H' = 1$, 3 and 10; 369
to 504 per configuration and length). Without the limits, the median and both quartiles equal $R$ of the
$3R$ entries in every configuration with several nodes per region, the bound of
Proposition~\ref{prop:nostorage}.}
\label{fig:length}
\end{figure}

Node-level costs offer a second route, as Section~\ref{sec:kappa} predicts. %
\shnew{Indeed, with 12 nodes in four regions, a node-level cost raises the exact full-plan share from 0.64 at
$\kappa = 0$ to 0.71 at $\kappa = 3\times10^{-4}$ and 0.81 at $\kappa = 1$, although a node storage limit is active somewhere in the
horizon at 58\% and 1\% of calls rather than 87\%,}%
{} and with six regions at
$\kappa = 3\times10^{-4}$ the share remains when the calls are re-solved without the limits (0.69 before and 0.72
after, on the windows complete in both). Moreover, in these networks and up to $\kappa = 3\times10^{-3}$, the tracking error, i.e.\ the root mean square difference between the realised regional totals and their targets, relative to the reference totals, barely changes,
whereas $\kappa = 1$ is a stress test that multiplies it by about two to three (Supplement~G.1). As Section~\ref{sec:kappa}
anticipates, however, the directions that a node-level cost adds can be weak in one call and much stronger over a
window. With 12 nodes in four regions and $\kappa = 3\times10^{-4}$, one call identifies a median of 11 of the 12
current-plan directions exactly, but only 4 at the noise-aware threshold (5 and 5 at $\kappa = 0$), whereas the median precision ratio of the
weakest identified direction of a window rises from $0.0013$ after one step to $3.1$ after ten. For the baseline at $\kappa = 0$, Fig.~\ref{fig:length}
shows the exact identified share of the current plan against the window length, and Supplement~G.2 illustrates on two windows the two ways
in which a window helps (Section~\ref{sec:windows}).

However, a binding limit is not enough on its own. With expensive actions ($\rho = 1$), the full-plan share falls to
0.41 exact and 0.31 noise-aware with four regions, and to 0.09 and 0.02 with six, although limits still bind at
81--85\% of calls. This is consistent with Proposition~\ref{prop:one}, under which a binding limit raises the rank of a
call only when two further conditions hold.

\subsection{Robustness to the network generator}\label{sec:connected}\label{sec:outlets}

Two features of the generator could make the result an artefact of how the networks are built. First, random
balanced regions are often not connected (in the networks of Section~\ref{sec:prevalence}, only 16 of the 48 regions
with six regions per network, and 11 of the 32 with four, induce a weakly connected subgraph), and a region that is
not connected is an odd unit to set a target for. Second, the outlets run down to their floors (in four of the
networks below, with connected regions, an outlet floor is active somewhere in the horizon at 58--64\% of executor
calls), so the result could rest on empty outlets. We check both on 16 new 12-node networks, with $\rho = 0.01$ and
$\kappa = 0$. For the first, we compare a random balanced partition with a connected one, drawn at random among all
such partitions, with six and with four regions, and with four regions also with a connected partition that has an
outlet in every region (15 networks, since one has no such partition). For the second, we give every outlet node a
reserve of 300 units below its floor, which is deeper than any outlet node can lose over an episode (Supplement~F), and in no episode
with the reserve did an outlet floor become active. We refer to the full-plan share with the reserve divided by the
\sht share without it as the \emph{retention ratio}.

\shnew{Before running these checks, we fixed what would count as the result holding, namely that connected regions lower
the exact full-plan share by at most 0.10 on average, that the reserve keeps at least half of the share (a retention
ratio of at least 0.5), in both cases also with any one network left out, and that the share still falls by at least
0.10 when the storage limits are removed. We also fixed when a reading is \emph{inconclusive}, a verdict that takes priority over a reading
that holds, for example when too few windows are matched, i.e.\ when too few combinations of network, plan type and
start day have a complete window in both runs, and that, for a valid and conclusive check, the result \emph{depends on reachable outlet floors}
if the share with the reserve is below 0.10 (Supplement~G.3 gives the full rules).}

\begin{widetable}
\centering
\caption{Robustness checks, 16 new 12-node networks, $\kappa = 0$. Top: mean of the per-network differences in exact
full-plan share, connected minus random partition, on matched windows (noise-aware values within 0.01), the range of
that mean with one network left out, and the share the connected partition loses when every logged call is re-solved
without node storage limits, on its matched windows that are complete in both solves. Bottom, on the connected partitions: exact
full-plan share without and with the outlet reserve, as means of per-network shares on the windows complete in both
runs, the retention ratio with its smallest leave-one-network-out value in brackets, its bounds over all windows,
and the reading (Supplement~G.3).}
\label{tab:connected}\label{tab:outlets}
\small
\begin{tabular}{@{}lccc@{}}
\toprule
Connected regions & Difference & Leave one out & Lost, no limits \\
\midrule
6 regions                 & $-0.073$ & $-0.092$ to $-0.034$ & 0.46 \\
4 regions                 & $-0.047$ & $-0.057$ to $-0.012$ & 0.60 \\
4 regions, outlet in each & $-0.002$ & $-0.017$ to $+0.009$ & 0.64 \\
\midrule
Outlet reserve & Without / with & Ratio (worst) & Bounds, reading \\
\midrule
6 regions                 & 0.470 / 0.365 & 0.78 (0.76) & 0.75--0.84, holds \\
4 regions                 & 0.589 / 0.322 & 0.55 (0.51) & 0.47--0.64, inconclusive \\
4 regions, outlet in each & 0.636 / 0.000 & 0.00 (0.00) & 0.00--0.07, outlet floors \\
\bottomrule
\end{tabular}
\end{widetable}

Requiring connected regions costs only a few points of full-plan share on average (Table~\ref{tab:connected}), which
is within the tolerance for all three partitions, although only narrowly with six regions when one network is left
out ($-0.092$), and identification still depends on the node storage limits. The effect varies by plan type and by
network, and in two networks no window identifies the full plan with connected regions (Supplement~G.4). %
\shnew{In a subsample of four networks, with both their random and connected partitions, releasing at every logged call one limit that is active with a positive multiplier at a
time, with the other active rows held fixed, shows that ceilings, almost all at nodes without an outlet, account for
28--48\% of the step-rank gains, and that no limit on the first predicted level raises the step rank, as
Remark~\ref{rem:today} states.}%
{}

With the outlets kept off their floors, the result holds with six regions and is inconclusive with four, since there
the bounds on the retention ratio over all windows (0.47--0.64) lie on both sides of 0.5. When every region has an
outlet, in contrast, the full-plan share falls to zero, so the result there depends on reachable outlet floors.
Indeed, without the reserve, re-solving the logged calls without the outlet floors alone removes the whole full-plan share in
that partition, and nearly half of it in the other two, whereas with six connected regions and the reserve, the limits at nodes
without an outlet account for the share that remains (re-solving without them, but with the outlet ceilings kept,
leaves no full-plan window; Supplement~G.5).
{}

\shnew{Among the random and connected four-region partitions with an outlet in every region,}{} identification fails on the network totals, i.e.\ the sums over regions,
of the current plan's second and third entries, $\mathbf{1}^\top\theta_{t_0+1}$ and $\mathbf{1}^\top\theta_{t_0+2}$.
Of the 1,333 complete windows with the reserve, none identifies both totals, while 6 identify the first alone and 14
the second alone. The following remark explains this loss for calls that meet its conditions.

\shnew{\begin{remark}[Network totals and outlet flows]\label{rem:outlets}
Consider the executor with $\kappa = 0$ and $H = 3$, and suppose that each region has exactly one outlet edge and
that, on the piece of every logged call of a window, no storage limit of an outlet node is active and the outlet flow
bounds are active on the same days of the horizon at every outlet. Then a target change that is equal in every region
moves only the outlet flows, the window identifies the network totals of the current plan in at most one combination,
and $\dex \le 3R - 2$. The proof is in Supplement~B.2.
\end{remark}}

\shnew{In the cases with an outlet in every region, this outlet-only response appears at every call in
974 of the 1,333 complete windows, and all of these have $\dex \le 3R - 2$ (Supplement~G.5).}

\section{Estimating the plan}\label{sec:estimator}

\shnew{In this section, we ask whether local identification at the true plan makes an estimate of the plan reliable. To
that end, we fit the plan to noisy logged actions with a local estimator that is not given the executor's active sets,
and compare it with fits that are. Note that the estimator serves to illustrate the gap between identification and estimation,
and we do not propose it as a method.}

\paragraph{Estimator.} In a window, the levels and forecasts are known (Assumption~\ref{as:exec}), and each logged
action $\tilde a_t$ carries noise of standard deviation $\sigma$ (Assumption~\ref{as:noise}). The unknowns are the
schedule entries $\vartheta \ge 0$ that the window reads, and we minimise
\begin{equation}\label{eq:loss}
  L(\vartheta) = \sum_{j=0}^{H'-1} \bigl\| a^0(s_{t_0+j}, E_j\vartheta) - \tilde a_{t_0+j} \bigr\|^2
     + \mu\,\|\vartheta - \vartheta_{\mathrm p}\|^2 ,
\end{equation}
where $a^0(s, \theta)$ is the executor's first action at level $s$ and plan $\theta$ (with the logged forecasts),
$\vartheta_{\mathrm p}$ is the persistence plan, in which every target equals the region's total on the window's first
day, and $\mu = 10^{-6}$. %
\shnew{Since $a^0$ is piecewise affine in the plan, $L$ need not be convex across the boundaries of its pieces. The
estimator therefore takes Gauss--Newton steps on the pieces that its candidates visit and, when these fail, minimises
$L$ exactly over those pieces and then tries neighbouring pieces, accepting a candidate only if re-running the executor confirms that $L$ fell.
It uses eight starts built from persistence and returns the fit with the lowest $L$, and none of its stopping rules
guarantees a local minimum (Supplement~G.6).}%
{}

\shnew{\paragraph{Comparators.} Three comparators use the same noise draws and are given the true active sets. The
\emph{matched} fit minimises~\eqref{eq:loss} with each call's first action replaced by the affine map of its true
piece, extended beyond that piece, and the \emph{piece-constrained} fit also keeps every call on its true piece, both
with the same prior, $\mu$ and $\vartheta \ge 0$. The third is the BLUE of Section~\ref{sec:estimand}, i.e.\ least
squares on the same affine maps, without prior or bound. Lastly, persistence serves as a baseline.}

\shnew{\paragraph{Grading.} We grade only the $\dex$ identified directions, since the logged actions do not determine the
others. Letting $e$ denote the error of the estimated current plan, we use, at positive noise,
$z^2 = e^\top F e / \sigma^2$, with $F$ the matrix~\eqref{eq:profiled}, i.e.\ the sum of the squared errors along the
identified directions, each divided by the variance of its BLUE. For the BLUE, $z^2$ is thus the normalised
estimation error squared on the identified directions \cite{barshalom2001estimation}, and, given the true local maps
and Gaussian logging noise, as in our experiment, it follows a chi-square law with $\dex$ degrees of freedom. Without
noise, and to compare a fit with persistence, we use instead the \emph{identified error} $\|V^\top e\|/\bar r$, where the columns of $V$ are the eigenvectors $v_i$ with
$\lambda_i > 0$, and we say that a fit \emph{recovers} the identified directions when the error along each of them, $|v_i^\top e|/\bar r$, is at most $10^{-5}$.
Lastly, the estimator has stopped above a known better point of its own objective when the true plan, or the
piece-constrained fit, has an $L$ lower than the estimate's loss $L_{\mathrm{loc}}$ by more than
$10^{-6}(1+L_{\mathrm{loc}})$.}

\shnew{\paragraph{Setting.} We use the eight 12-node networks of Section~\ref{sec:prevalence}, with four and with six
regions, $\kappa = 0$ and $3\times10^{-3}$, $\rho = 0.01$, ten-day windows starting on days 0, 8 and 16, and action
noise of standard deviation 0, 1\% and 10\% of the median action capacity. Of the 288 windows, the 287 that are complete
(Section~\ref{sec:estimand}) are graded, and the other has an uncertified call. Medians pool windows within a configuration, shares are means of per-network
shares, and ranges are across the four configurations and, where stated, the two positive noise levels.}

\begin{widetable}
\centering
\caption{The estimator against the matched fit, the piece-constrained fit and the BLUE (287 ten-day windows, 12 nodes, four and six regions,
$\kappa = 0$ and $3\times10^{-3}$; estimator with prior and starts built from persistence). Rows give medians or shares of windows;
ranges are across configurations and noise levels. Five matched fits, all at noise 10\%, are unavailable, and the matched column uses the others.}
\label{tab:estimator}
\small
\begin{tabular}{@{}lcccc@{}}
\toprule
 & Estimator & Matched & Piece-constrained & BLUE \\
\midrule
Median $z^2/\dex$, noise 1\% and 10\% & 1.03--1.34 & 0.90--1.03 & 0.32--0.85 & 0.90--1.04 \\
$z^2$ above the chi-square 0.99 quantile, noise 1\% and 10\% & 8--31\% & 0--1\% & 0\% & 0--1\% \\
All identified errors at most $10^{-5}\bar r$, no noise & 69--79\% & 86--97\% & 86--96\% & -- \\
\quad in windows that identify the full plan & 84--98\% & 84--98\% & 84--98\% & -- \\
Worse than persistence, noise 0 and 1\% & 0--6\% & 0--6\% & 0--4\% & -- \\
Worse than persistence, noise 10\% & 44--54\% & 45--53\% & 33--47\% & -- \\
Stops above a known better point, noise 0; 1\% and 10\% & 31--57\%; 21--54\% & -- & -- & -- \\
\bottomrule
\end{tabular}
\end{widetable}

\paragraph{Results.} With noise, the estimator's error is similar in size to that of the matched fit in most windows
(Supplement~G.6), but large errors are frequent (Table~\ref{tab:estimator}): $z^2$ exceeds the chi-square 0.99 quantile in 8--31\% of windows, against 0--1\% for
the matched fit and the BLUE. Note that this calibration holds for the BLUE, but not in general for the regularised
matched fit, nor for the piece-constrained fit, which also imposes the conditions that define each piece, and whose median
$z^2/\dex$ is below one. Without noise, the estimator recovers the identified directions in 69--79\% of windows, and in 84--98\% of
the windows that identify the full plan, as often as the fits that are given the true pieces. Moreover, it is worse
than persistence in at most 6\% of windows at noise 0 and 1\%, whereas at 10\% it is worse in about half of the
windows, as is the matched fit. Lastly, the
estimator stops above a known better point of its own
objective in 31--57\% of windows without noise and 21--54\% with noise.

\shnew{None of the start strategies that we tested without the true plan removed these large errors, and a mixed-integer search for
better points found no independently validated improvement larger than the tolerance of the verdict (Supplements~D,
E.2 and~G.6). Moreover, without noise and without the prior term, no examined end point at an identified error of 1\%
of the median regional reference total or more reproduced the logged actions, although near-exact fits at 0.1--0.4\%
exist, and whether they are separate plans remains open. Therefore, local identification strength at the true plan
need not predict how fits that end far from it behave.}

\section{Plan revisions}\label{sec:revisions}

\shnew{As stated in Assumption~\ref{as:sched}, we assume no plan revisions within the window. In order to probe its role,
we let the planner revise the schedule during the window, allowing any target that the executor reads to depart from
its value in the schedule in force on the window's first day by at most 1\% of the region's reference total, estimate the current plan as read by the first call, and search, with a first-order screen,
for revisions that distort the estimate of Section~\ref{sec:estimator} without showing in its fit to the logged
actions. We say that a revision goes undetected when the fit's sum of squared action residuals, divided by $\sigma^2$
with $\sigma$ at 1\% of the median edge capacity, stays at or below the 0.99 quantile of a chi-square law whose
degrees of freedom are the number of logged action entries minus the number of unknown plan entries, which we use as
a diagnostic threshold rather than a calibrated test (Supplement~E.5 gives the screen). Without
action noise, eleven of these revisions go undetected although they distort the estimate, which in each of them is
off, along the 18 identified directions, by 3.3--4.7\% of the median regional reference total in Euclidean norm. The
largest error in a single target is 1.07--1.63\% of its region's reference total, against a revision of 1\%. All
eleven occurred with 12 nodes in six regions at $\kappa = 0$, in windows whose unrevised version identifies the full
plan, across seven networks whose fits without revision were essentially exact. Therefore, small revisions can produce
\sht estimation errors that the action misfit does not reveal, even in windows that identify the full plan without
revision.}

\section{Discussion and limitations}\label{sec:discussion}

The precision we report is that of the action channel, i.e.\ of the logged actions given the executor's inputs and
the true local maps (Remark~\ref{rem:noise}). It therefore takes the levels and inflows as exact inputs of the executor,
but uses none of the information that the flow balance adds when they are exact. Indeed, with exact levels and inflows, on a day on which no level is clipped, the flow balance
$s_{t+1} - s_t - x_t = B a_t$ fixes $B a_t$. Since the objective and the constraints of~\eqref{eq:exec} depend on the
first action only through $B a^0$, through its cost $\rho\|a^0\|^2$ and through its capacity bounds, the applied
action is then the unique flow of smallest norm, within the capacity bounds, that produces this change of the levels,
whatever the action-logging noise. Hence, in a window in which no level is clipped, every logged action can be replaced by the applied one, and what
the window identifies is then given by Definition~\ref{def:ident} without noise, and the question of precision moves to the errors in the levels and inflows themselves, which we do not treat.

Besides this scope of the precision, the study has several limitations. First, we use synthetic networks only. Second, we do not treat structured errors in levels, forecasts
or the executor model, which can imitate plan changes, nor reliable estimation under revisions, global uniqueness, or
the uncertainty of the estimator. Third, the estimator was run only at 12 nodes{}. Lastly, outlets kept off their floors were tested only at 12 nodes, with cheap actions and
\sht $\kappa = 0$, and connected regions only with cheap actions.

Logging the plan itself is the simplest way to make it auditable. When the plan is not logged, however, as in past
operation or when it is recomputed at every step without revising the targets that successive calls share (revisions
are the subject of Section~\ref{sec:revisions}), or when a logged plan must be checked against what the executor
actually tracked, the results suggest which other logs an operator should keep, namely the levels, the inflows, the
applied actions, the forecasts and the executor itself, and, since these need not determine the active sets
(Remark~\ref{rem:logonly}), ideally also the active constraints of each call. Without
them, an auditor can still consider every combination of pieces that is consistent with the log, together with the
plans in it that reproduce the applied actions, which the flow balance recovers when levels and inflows are exact and no level is clipped, including the last level of the window, and a combination of the plan is then established if it takes the same
value at all of these plans. They also suggest that node-level limits or costs can reveal directions of a regional plan that the actions would
otherwise hide. However, both suggestions are our reading of results in synthetic networks, and testing them on
operational data remains future work.

\section*{Code and data availability}
The code of the main experiments is available at \url{https://github.com/fmpr/storage-limits-identifiability}, together
with a link to the archived experiment records and scripts that check against them the worked case, the tables, the
data of Fig.~\ref{fig:length} and most other numbers reported in the paper and its supplement. Its README lists what each
script checks.

\section*{Declaration of generative AI and AI-assisted technologies in the manuscript preparation process}
During the preparation of this work, the author used Claude (Anthropic) and Codex (OpenAI) to assist with developing
the simulation code, checking the proofs, and editing the text. After using these tools,
the author reviewed and edited the content as needed and takes full responsibility for the content of the
publication.

\end{document}


\title{Supplement to ``Storage limits and the local identifiability of regional plans in receding-horizon
control''}
\author{Filipe Rodrigues}
\date{}
\maketitle

Equation, lemma and section numbers without a letter refer to the paper. The README of the code repository lists the scripts that recompute numbers reported here, and which numbers each one checks.

\section*{A. Exact certification and the worked case}
\setcounter{table}{0}
\renewcommand{\thetable}{A\arabic{table}}

\subsection*{A.1 Degenerate calls and the window count}

Throughout, the logged executor inputs (levels, inflows and forecasts) are held fixed and only the plan entries are
perturbed. Near the true schedule, the first action of a call is piecewise affine in the plan. Each piece is labelled
by a set $A$ of held rows (Lemma~\ref{P-lem:piece}), has a first-action map $O J_A$, and comes with a cone of plan
changes along which the call stays on that piece. A regular call, with strict complementarity, lies inside one piece.
When a tight row has a zero multiplier (a \emph{weak} row), several pieces can meet at the true schedule. The call is
\emph{inert} if it nevertheless has one first-action map, and it then enters the window matrix $M$
of~\eqref{P-eq:window} with that map. We use three certificates. The first shows, without enumeration, that every weak
row stays tight along the solution map of the other held rows, so that one affine solution map holds throughout a
neighbourhood. The second shows the same for the first action only. The third enumerates the incident pieces, takes the
map of one full-dimensional piece as reference, and compares each piece's map with it on the span of that piece's cone.
If two maps differ there, the call is \emph{switching}.

A window with switching calls has no single matrix $M$. Let $\omega$ assign one incident piece to each of its calls,
let $M_\omega$ stack the corresponding maps as in~\eqref{P-eq:window}, and let $C_\omega$ be the cone of changes of
$\vartheta$ that realise $\omega$ at every call. To first order, a change is invisible in the logged actions if it lies in
\[
  N = \bigcup_{\omega} \bigl(\ker M_\omega \cap C_\omega\bigr) .
\]
A current-plan functional is identified if it vanishes on $E_0 v$ for every $v \in N$, so
$\dex = d_u - \rank\bigl(E_0 \operatorname{span} N\bigr)$. When one assignment covers a whole neighbourhood of the plan,
its cone is the whole space, $N = \ker M$, and this is the count~\eqref{P-eq:dex}. A full-dimensional cone alone is not
enough, because a cone can meet $\ker M_\omega$ only at zero (the positive quadrant meets $\ker[1\ \ 1]$ only at the
origin). Dropping the cones while keeping every incident assignment gives the bound
$d_u - \rank\bigl(E_0 \operatorname{span} \bigcup_\omega \ker M_\omega\bigr) \le \dex$. A call that cannot be certified
is dropped from the window together with its cone restriction, which removes its rows from every $M_\omega$. Both
changes can only enlarge the invisible set, so they give lower bounds. The cones are polyhedral. We compute their implicit equalities exactly, certify each with
a Farkas certificate, and certify each cone's dimension with a point in its relative interior.

Across the three sets of runs of Section~\ref{P-sec:evidence} (the sweep, the connected regions and the outlet check),
we analysed 178,605 windows of lengths $H'$ from 1 to 10. No call in them was certified switching. In 1,895 of them
some call could be shown neither inert nor switching, so whether it switches is unknown, and we report a lower bound
there. Every complete window in the paper therefore has a single map $M$. The computation also checks Assumption~\ref{P-as:local}
exactly. Of the 65,790 calls of these runs, the 1,073 at which it cannot be established are left uncertified. At 1,257
certified calls, the tight rows with a zero multiplier make the set of all tight rows linearly dependent, which
Assumption~\ref{P-as:local} allows.

\subsection*{A.2 Exact arithmetic}

Floating-point ranks fail here. In 675 windows of the 12-node sweep, the smallest nonzero singular value of $M$ is
below about $10^{-14}$ of the largest (and in 23 more from a variant with target bands that the paper does not use). We therefore read the logged data (levels, inflows,
forecasts, plan, capacities and storages) as their exact binary values and the cost parameters as the decimals they were
written as ($\rho = 0.01$ is read as $1/100$). We multiply the objective of~\eqref{P-eq:qp} by the smallest integer that
makes its matrices integral. Pieces, multipliers, ranks and kernels are then computed over the rationals. A kernel is
computed on a subset of rows and checked exactly against the remaining rows, with a full rational null-space
computation when that check fails.

Strengths come from the profiled information~\eqref{P-eq:profiled}. In the flagged windows, those whose singular values
are too spread for floating point, $F$ is formed exactly from the rational $M$. Four flagged 12-node windows were
recomputed independently at 100 digits, with the same counts of noise-aware directions. On 1,952 windows where both
routes were run (1,668 at 12 nodes and 284 at 24), $\rank F = \dex$ in every window, the counts of noise-aware
directions agree in every window, and strengths above the exact route's numerical floor agree to $2.6\times10^{-5}$
relative. Eight exact-route strengths in this comparison were stored as zero and are excluded from that figure. Some
flagged 12-node windows
contain identified directions with strength between $10^{-10}$ and $10^{-7}$. The exact route stores these as zero,
meaning below its numerical floor, not unidentified. That floor is at most $1.45\times10^{-8}$ of the smallest squared
threshold, so no count changes. At 24 nodes, 1,149 windows (851 with 12 regions, 298 with 8) take the exact route,
with $\rank F = \dex$ in all of them and no strength below the floor.

\subsection*{A.3 The worked case}

The network of Section~\ref{P-sec:worked} has
\[
  B = \begin{bmatrix} -1 & 0 \\ 1 & -1 \end{bmatrix}, \qquad \Phi = \begin{bmatrix} 1 & 1 \end{bmatrix},
\]
with the transfer from node~0 to node~1 in the first column and the drain out of node~1 in the second, and a forecast
inflow of one unit a day into node~0. Across the three runs, the executor visits the four pieces of Table~\ref{tab:A-pieces}: the original run visits the
first two, the comparison run only the first, and the third run, which differs from the original run only in a day-3 target
of 15 (see below), all four. The first two are
those of Table~\ref{P-tab:pieces}, here with their exact maps. On the third, the executor plans to stop draining
tomorrow, and on the fourth it stops today.

\begin{table}[h]
\centering
\caption{First-action maps of the worked case, exact. Rows: the day's transfer and drain. Columns: the current and the
next target. Weak rows are tight with a zero multiplier.}
\label{tab:A-pieces}
\small
\begin{tabular}{@{}p{0.2\linewidth}p{0.3\linewidth}cc@{}}
\toprule
Piece & Rows held (weak rows) & $O J$ & Rank \\
\midrule
Free & none (both transfer lower bounds) &
$\begin{bmatrix} 0 & 0 \\ -\frac{10100}{10301} & -\frac{100}{10301} \end{bmatrix}$ & 1 \\[10pt]
Floor & node~1's end-of-horizon floor (none) &
$\begin{bmatrix} -\frac{25}{5176} & -\frac{1275}{2588} \\[2pt] -\frac{5075}{5176} & -\frac{25}{2588} \end{bmatrix}$ & 2 \\[10pt]
Drain stops tomorrow & tomorrow's drain at zero (transfer bounds) &
$\begin{bmatrix} 0 & 0 \\ -\frac{100}{201} & -\frac{100}{201} \end{bmatrix}$ & 1 \\[10pt]
Drain stops today & today's drain at zero (transfer bounds) & $\begin{bmatrix} 0 & 0 \\ 0 & 0 \end{bmatrix}$ & 0 \\
\bottomrule
\end{tabular}
\end{table}

\paragraph{Adjacency.} The original run and the comparison run differ only in the day-11 target. On day~10 both are at level
$(11.5, 1.500098)$. The original run's first action is $(0.243842, 0.999976)$ and the comparison run's is $(0, 0.992719)$. Move the
day-11 target along $13 + 0.75\,\tau$, from the original run ($\tau = 0$) to the comparison run ($\tau = 1$). On the floor piece,
the floor's multiplier on day~10 is affine in $\tau$, and it vanishes at $\tau^* \approx 0.659935$, a day-11 target of
about 13.49495. On the free side it is zero. At $\tau^*$ the call is switching: of its eight incident assignments of
held rows, the full-dimensional ones give exactly two distinct maps, the free and the floor map. Below $\tau^*$ the call
is on the floor piece and above it on the free piece. Releasing the floor from the original run's programme gives the comparison run's
Jacobian and, at the comparison run's data, its solution. On the free piece both transfer lower bounds are tight with zero
multipliers, the gradients of the held and weak rows are linearly independent (the linear independence constraint qualification, LICQ), and the call is certified inert. This degeneracy is generic at $\kappa = 0$ for transfers
inside a region that no other limit constrains, for the same reason that the transfer row is zero.

\paragraph{Windows.} Table~\ref{tab:A-windows} gives the windows of Section~\ref{P-sec:worked}. Strength is the
square root of an eigenvalue of $F$, in action units per plan unit, and the standard error of a direction at action noise
$\sigma$ is $\sigma$ divided by its strength, for a unit eigenvector of $F$ under the action-noise assumption of the
paper. In the comparison run, every window identifies only
the span of $(101, 1)$ in $(\theta_{t_0}, \theta_{t_0+1})$, with strength 0.981 along the unit vector of that span. With the floor binding, every window identifies the whole
current plan.

\begin{table}[h]
\centering
\caption{Windows ending on day 10 (comparison run $\to$ original run). F: free piece, B: floor piece. Strengths and the
standard error of the weaker direction ($\sigma = 0.05$) are those of the original run.}
\label{tab:A-windows}
\small
\begin{tabular}{@{}rclcccc@{}}
\toprule
$H'$ & $t_0$ & Pieces, original run & $\rank M$ & $\dex$ & Strengths & SE, weaker \\
\midrule
1  & 10 & B          & $1 \to 2$   & $1 \to 2$ & 0.981, 0.493 & 0.10 \\
2  & 9  & F\,B       & $2 \to 3$   & $1 \to 2$ & 0.985, 0.976 & 0.051 \\
3  & 8  & F\,F\,B    & $3 \to 4$   & $1 \to 2$ & 0.985, 0.976 & 0.051 \\
10 & 1  & F$^9$\,B   & $10 \to 11$ & $1 \to 2$ & 0.985, 0.976 & 0.051 \\
\bottomrule
\end{tabular}
\end{table}

\paragraph{When the gain vanishes.} The third run is the original run with a day-3 target of 15. On days 0--10 the executor is on the free
piece except on day~2, when the drain stops tomorrow, on day~3, when it stops today, and on day~10, when the floor
binds. Table~\ref{tab:A-spike} gives the windows that end on day~10. Those that start after day~3 ($H' \le 7$) behave
as in Table~\ref{tab:A-windows}: the floor takes $\dex$ from 1 to 2. The window that starts on day~3 ($H' = 8$) goes
from 0 to 1 and identifies only the day-4 target, because the day-3 action reads nothing. For $H' = 9$ and 10, the window
rank still rises by one but $\dex$ does not. With the day-11 target at 13.75, so that the floor does not bind, the
window kernel contains a change $v$, with $v \in \ker M_{\mathrm{comp}} \cap \ker E_0$, that leaves the current plan unchanged, raises the day-11 target by one,
and ends in the entries $(1/10201, -1/101, 1)$ on days 9--11. The floor reads it on day~10, the window's last call, so
with $E_j$ indexed from the window start as in~\eqref{P-eq:window}, $q\,E_{H'-1}\,v = -100/101 \ne 0$ ($E_8$ for
$H' = 9$, $E_9$ for $H' = 10$). Hence (ii$'$) of Corollary~\ref{P-cor:window} holds and (iii) fails. The
new reading resolves this nuisance direction and leaves the identified current-plan span as it was.

\begin{table}[h]
\centering
\caption{Third run (day-3 target 15), windows ending on day 10 (day-11 target 13.75 $\to$ 13, i.e.\ without and with
the floor binding). Y: drain stops tomorrow, Z: drain stops today. Strengths and standard error ($\sigma = 0.05$) of the
identified directions, with the floor binding (the SE of the weaker one when there are two).}
\label{tab:A-spike}
\footnotesize\setlength{\tabcolsep}{4pt}
\begin{tabular}{@{}rclccccc@{}}
\toprule
$H'$ & $t_0$ & Pieces, floor binding & $\rank M$ & $\dex$ & Identified & Strength & SE \\
\midrule
1  & 10 & B & $1 \to 2$ & $1 \to 2$ & $(101, 1) \to$ all & 0.981, 0.493 & 0.10 \\
2--7 & 9--4 & F$^{H'-1}$\,B & $H' \to H'+1$ & $1 \to 2$ & $(101, 1) \to$ all & 0.985, 0.976 & 0.051 \\
8  & 3 & Z\,F$^6$\,B     & $7 \to 8$  & $0 \to 1$ & none $\to \theta_4$ & 0.980 & 0.051 \\
9  & 2 & Y\,Z\,F$^6$\,B  & $8 \to 9$  & $1 \to 1$ & $(1, 1)$           & 0.704 & 0.071 \\
10 & 1 & F\,Y\,Z\,F$^6$\,B & $9 \to 10$ & $1 \to 1$ & $(101, 1)$       & 0.981 & 0.051 \\
\bottomrule
\end{tabular}
\end{table}

\paragraph{A distant plan with the same actions.} The result is local. In the comparison run, raise the day-11 target by $3/4$
and lower the day-10 target by $0.495169$ (rounded), the amount that makes the day-10 drain on the piece where the drain stops
tomorrow equal the comparison run's. Earlier entries change by at most 0.005, and the current plan of the two-day window,
$(\theta_9, \theta_{10})$, by $(0.0049, -0.4952)$. Days 0--9 stay on the free piece and day~10 moves to the piece where
the drain stops tomorrow, with the same transfer as the comparison run. A floating-point replay reproduces every logged action,
with a largest discrepancy of about $1.4\times10^{-13}$. A fixed-piece calculation would have suggested much less room.
In the affine kernel of the comparison run's fixed pieces, with every later entry bounded by one plan unit in absolute value, the
componentwise absolute maxima of an invisible change of the current plan $(\theta_{t_0}, \theta_{t_0+1})$ are exactly
$(101^{-H'}, 101^{1-H'})$ for
$H' \ge 2$. For $H' = 1$ there is no later entry to bound and the affine kernel is unbounded. For $H' = 2$ the bound
is $(9.8\times10^{-5}, 0.0099)$, so the fixed-piece calculation would have bounded the change of the day-10 target by
about 0.0099. The bound need not be attained while the calls stay on their pieces: along the invisible direction,
tomorrow's planned drain on day~10 is $0.254831 - (100/101)\,\Delta\theta_{11}$, which a unit rise of the day-11 target
already makes negative.

\subsection*{A.4 A limit on the first predicted level can lower the step rank}

Remark~\ref{P-rem:today} states that a limit on a quantity that depends on the first action only never raises the
step rank. In the network above it can lower it. Take one call at level $(5, 1)$, with the same data ($H = 2$,
$\rho = 0.01$, $\kappa = 0$, capacity 5, storage 20, inflow one unit a day into node~0), and write the action schedule
as $y = (\text{transfer}_0, \text{drain}_0, \text{transfer}_1, \text{drain}_1)$.

With targets $(6.01, 4.97)$, the unique Karush--Kuhn--Tucker (KKT) point holds only node~1's end-of-horizon floor, with multiplier $1/50$.
Its schedule is $y = (1, 1, 1, 2)$, the predicted levels are $(5, 1)$ after one day and $(5, 0)$ after two, and every
other inequality is strictly slack. The first-action map is the floor map of Table~\ref{tab:A-pieces}, of rank 2.

With targets $(3.97, 3.98)$, the unique KKT point holds both of node~1's floors, after one day and after two, each with
multiplier $1/50$. Its schedule is $y = (2, 3, 1, 1)$, the predicted levels are $(4, 0)$ after one day and $(4, 0)$ after
two, and every other inequality is strictly slack. The first-action map is
\[
  O J = \frac{1}{2651}\begin{bmatrix} -2550 & -50 \\ -2550 & -50 \end{bmatrix},
\]
of rank 1. Holding node~1's floor on the first predicted level ties today's drain to today's transfer, so the two rows
coincide. Both calls are regular, so both maps are exact Jacobians. Adding the limit on the first predicted level
lowers the step rank from 2 to 1, as the remark allows. The worked-case build checks a second instance, at level $(12.5, 0.5)$ with targets $(12, 13)$: there too both of node~1's floors are held, and holding
the floor on the first predicted level as well as the end-of-horizon floor drops the step rank from 2 to 1.

\subsection*{A.5 What was predicted before the runs}

Every map, piece and window count in this section is exact and was computed over the rationals. The free, floor and
drain-stops-today maps were computed in code independent of the executor, before the final runs, together with the
windows of Table~\ref{tab:A-windows} and a table of third-run windows that assumed the floor binds on day~9. An
executor probe then showed that in the third run the floor binds on day~10 and that the drain stops tomorrow on
day~2. The windows of Table~\ref{tab:A-spike}, for the realised sequences, and the map of the drain-stops-tomorrow
piece were computed afterwards, with the same code. Given their sequences, the rows without that piece follow from the
earlier maps, but they were tabulated in the separate realised-sequence output. Two changes of the data were made during this exploratory
probing, before the final runs: the start of node~0 was changed, because with the first choice node~1 held about one
day's drain on day~10, and the capacity was lowered from 20 to 5, so that noise of 1\% of capacity falls below the
noise-aware threshold. The day-3 target was set to 15 rather than 16 to keep a
margin of 0.498 from a second switch. One frozen strength was wrong: the comparison run's ten-day strength is 0.980535, not the
frozen 0.9853, because the floating-point pseudoinverse used for the prediction dropped a nuisance singular value of about
$9\times10^{-19}$. Ranks and $\dex$ were unaffected. All comparisons were made against the corrected values.

\subsection*{A.6 The example of Remark~\ref{P-rem:logonly}, step by step}

The network of Remark~\ref{P-rem:logonly} has one node with one outlet edge, so that $B = -1$ and $\Phi = 1$, and the
executor has $H = 2$, $\rho = 1$ and $\kappa = 0$. We consider the call at $t = 0$, with level $s_0 = 5$, forecasts
$(\hat x_0, \hat x_1) = (0, 7)$, storage capacity $\bar s = 10$ and edge capacity $\bar a = 5$. Writing the action
schedule as $y = (a^0, a^1)$, the predicted levels are
\[
  \hat s_1 = 5 - a^0, \qquad \hat s_2 = \hat s_1 - a^1 + 7 = 12 - a^0 - a^1 ,
\]
and the call minimises
\[
  f(a^0, a^1) = (5 - a^0 - \theta_0)^2 + (12 - a^0 - a^1 - \theta_1)^2 + (a^0)^2 + (a^1)^2
\]
subject to $0 \le a^0, a^1 \le 5$ and $0 \le \hat s_1, \hat s_2 \le 10$. Since $f$ is strictly convex and the
constraints are linear, a point that satisfies the Karush--Kuhn--Tucker (KKT) conditions is the unique solution. In
order to find the two pieces of the remark, we therefore solve the KKT conditions with no row held and with the
end-of-horizon ceiling $\hat s_2 \le 10$ held, and check in each case that the result is feasible and, when the
ceiling is held, that its multiplier is positive.

\paragraph{No limit binds.} Setting both partial derivatives of $f$ to zero gives
\[
  a^1 = \hat s_2 - \theta_1, \qquad a^0 = (\hat s_1 - \theta_0) + (\hat s_2 - \theta_1).
\]
In words, the executor drains tomorrow as much as the end-of-horizon level exceeds its target, and today as much as the
two tracking errors together, since today's drain lowers both predicted levels while tomorrow's lowers only the second.
Substituting the predicted levels and solving the two linear equations gives
\[
  a^1 = \tfrac12\,(12 - a^0 - \theta_1), \qquad a^0 = \tfrac15\,(22 - 2\theta_0 - \theta_1).
\]
For the plan $(5, 7)$, this gives $y = (1, 2)$ and predicted levels $(4, 9)$, so no bound is reached and this is the
solution. The first action therefore responds to the plan as $(\partial a^0/\partial\theta_0, \partial a^0/\partial\theta_1)
= (-2/5, -1/5)$. Since the window has one call and no later entries, $M$ is this row, its kernel is spanned by
$(1, -2)$, and the call identifies $2\theta_0 + \theta_1$ only.

\paragraph{The ceiling binds.} For the plan $(4, 9.5)$, the formulas above give $y = (0.9, 0.8)$ and
$\hat s_2 = 10.3 > 10$, so the ceiling on the end-of-horizon level must bind. Holding $a^0 + a^1 = 2$, i.e.\
$\hat s_2 = 10$, the objective becomes
\[
  (5 - a^0 - \theta_0)^2 + (10 - \theta_1)^2 + (a^0)^2 + (2 - a^0)^2 ,
\]
whose minimiser is $a^0 = (7 - \theta_0)/3$. For the plan $(4, 9.5)$, this gives $y = (1, 1)$ and predicted levels
$(4, 10)$, every other bound is slack, and the ceiling's multiplier, i.e.\ the derivative of $f$ with respect to $a^1$
at this point, is $2\theta_1 - 18 = 1 > 0$. Strict complementarity therefore holds, and the first action responds to the
plan as $(-1/3, 0)$. With the end-of-horizon level pinned at 10, the next target enters only the term
$(10 - \theta_1)^2$, which does not depend on the actions, so the call identifies $\theta_0$ only.

\paragraph{Same log, different answers.} Both plans give $a^0 = 1$, and with a realised first inflow of 0 both give the
next level $s_1 = 4$. Near these two plans, the plans that give $a^0 = 1$ form a bent line: the segment
$2\theta_0 + \theta_1 = 17$ with $1 \le \theta_1 \le 9$, on which no limit binds, and the half-line $\theta_0 = 4$ with
$\theta_1 \ge 9$, on which the ceiling holds, binding for $\theta_1 > 9$. The two meet at $(4, 9)$, where the ceiling's multiplier
$2\theta_1 - 18$ vanishes (below $\theta_1 = 1$, tomorrow's drain reaches its capacity of 5). The log
$(s_0, x_0, a_0, s_1) = (5, 0, 1, 4)$ is consistent with both branches. In the interior of each branch, where the first action is locally affine in the
plan, the answer to Problem~\ref{P-prob:main} is $2\theta_0 + \theta_1$ on the first and $\theta_0$ on the second, while
at the junction $(4, 9)$ the call has no single local map.

\paragraph{Relation to Proposition~\ref{P-prop:one}.} The ceiling is a limit on a later predicted level, with
$h = (-1, -1)$ and $h^\top y \le -2$. On the free piece, $T = Q^{-1}$ with
$Q = \bigl[\begin{smallmatrix} 6 & 2 \\ 2 & 4 \end{smallmatrix}\bigr]$, so that $T h = (-1/10, -1/5)$,
$h^\top T h = 3/10$ and the correction pattern is $p = -1/10$. The whole schedule responds to the plan as
$J = \bigl[\begin{smallmatrix} -2/5 & -1/5 \\ 1/5 & -2/5 \end{smallmatrix}\bigr]$, so the plan sensitivity is
$q = h^\top J = (1/5, 3/5)$, and~\eqref{P-eq:rankone} gives $(-2/5, -1/5) + \tfrac{1}{3}(1/5, 3/5) = (-1/3, 0)$, the
map of the ceiling piece. Since the first action is a scalar, $p$ lies in $\col(O J)$ and condition (i) fails, while
$q$ is not a multiple of $(2, 1)$ and (ii) holds. The step rank therefore stays at one, as the proposition states, but
the identified combination changes from $2\theta_0 + \theta_1$ to $\theta_0$.

\paragraph{A two-call example.} This change of combination can raise $\dex$ at an unchanged step rank, as stated after
Corollary~\ref{P-cor:window}. Take the same executor and a window of two calls, the first at level 6 with zero
inflows and forecasts and targets $(4.5, 4)$, whose drain of 1 leaves level 5, and the second with forecasts $(0, 7)$
and targets $(4, \theta_2)$. For $\theta_2 = 7$, no limit binds, the second call identifies $2\theta_1 + \theta_2$, and
$\dex = 1$. For $\theta_2 = 9.5$, its storage ceiling at the end of the horizon binds, so that it identifies $\theta_1$
alone, and $\dex = 2$, although both calls keep step rank one.

\paragraph{Check.} We confirmed both solutions in exact rational arithmetic by enumerating every set of at most two held
rows (the programme has two variables), solving the KKT conditions for each and keeping those that are feasible and
have nonnegative multipliers. Each plan has exactly one such point, the one given above.

\section*{B. Proofs of the main results}
\setcounter{equation}{0}
\renewcommand{\theequation}{B\arabic{equation}}
\renewcommand{\thelemma}{B\arabic{lemma}}

This section holds the proofs of Section~\ref{P-sec:prop} (Lemma~\ref{P-lem:update}, Proposition~\ref{P-prop:one},
Corollary~\ref{P-cor:window} and Remark~\ref{P-rem:today}), of Remark~\ref{P-rem:outlets} and of
Proposition~\ref{P-prop:nostorage}. Section~B.2 also sets up the response problem used in B.3 and in Section~C.

\subsection*{B.1 Proofs of Section~\ref{P-sec:prop}}

\begin{proof}[Proof of Lemma~\ref{P-lem:update}]
$T g$ is the minimiser of $\tfrac12 y^\top Q y - g^\top y$ subject to $C_{A^-} y = 0$. Let
$y = T g - \alpha\, T h$ with $\alpha = h^\top T g / h^\top T h$, so that $h^\top y = 0$ and $C_{A^-} y = 0$. Stationarity on
$A$ requires $Q y - g \in \row C_{A^-} + \operatorname{span}(h)$. Now
$Q y - g = (Q T g - g) - \alpha (Q T h - h) - \alpha h$, and the first two brackets lie in $\row C_{A^-}$ by
stationarity of the smaller problem. Hence $T_A g = T g - T h\,(h^\top T h)^{-1} h^\top T g$ for every $g$. Finally,
$h^\top T h = (Z^\top h)^\top (Z^\top Q Z)^{-1} (Z^\top h)$, which is positive since $Z^\top h \neq 0$ exactly when $h$
is not in $\row C_{A^-}$. Multiplying by $-D$ gives $J_A$.
\end{proof}

\begin{proof}[Proof of Proposition~\ref{P-prop:one}]
By~\eqref{P-eq:rankone}, $O J_A = O J - p\,r^\top$ with $r^\top = q/(h^\top T h)$, a rank-one change, so the rank moves by
at most one.
If (i) and (ii) hold, take $\delta\theta$ with $O J\,\delta\theta = 0$ and $q\,\delta\theta \neq 0$. Then
$O J_A\,\delta\theta$ is a nonzero multiple of $p$, so $p \in \col(O J_A)$. Every $O J w = O J_A w + p\,(r^\top w)$, so
$\col(O J) \subseteq \col(O J_A)$, and $\col(O J_A) = \col(O J) + \operatorname{span}(p)$, one dimension larger by (i).
Conversely, if $p \in \col(O J)$ then $\col(O J_A) \subseteq \col(O J)$, and if $q \in \row(O J)$ then
$\ker(O J) \subseteq \ker(O J_A)$. Either way the rank cannot rise.
If the rank drops, $\col(O J) \subseteq \col(O J_A) + \operatorname{span}(p)$ forces $p \in \col(O J)$, and the transposed
argument forces $q \in \row(O J)$. With $p = O J x$ and $r^\top = w^\top O J$, the rank of $O J - O J x\, w^\top O J$ is
$\rank(O J) - 1$ exactly when $w^\top O J x = 1$ (Cline and Funderlic, 1979, Corollary~2.1). Since $r^\top x = q x/(h^\top T h)$, this is
$q x = h^\top T h$, and it does not depend on the choice of $x$ since $q \in \row(O J)$.
\end{proof}

\begin{proof}[Proof of Corollary~\ref{P-cor:window}]
With $r^\top = q/(h^\top T h)$ as in the proof of Proposition~\ref{P-prop:one}, under (i), $O J_A x = 0$ means $O J x = p\,(r^\top x)$, which by (i) forces $r^\top x = 0$ and then $O J x = 0$. So
$\ker(O J_A) = \ker(O J) \cap \ker q$. Applied to block $j$ of the window, $\ker M_A = K \cap \ker \ell$ with
$K = \ker M$ and $\ell = q E_j$, so $\dex$ cannot fall. Since
$\dim E_0 K = \dim K - \dim(K \cap \ker E_0)$: if $\ell$ vanishes on $K$, nothing changes. Otherwise
$\dim(K \cap \ker\ell) = \dim K - 1$, and $\dim(K \cap \ker E_0 \cap \ker \ell)$ equals $\dim(K \cap \ker E_0)$ if
$\ell$ vanishes on $K \cap \ker E_0$ and is one smaller if not. In the first case $\dim E_0 \ker M_A$ falls by one and
$\dex$ rises by one. In the second it is unchanged.
\end{proof}

\begin{proof}[Proof of Remark~\ref{P-rem:today}]
If $h = O^\top g$, then, with $r^\top = q/(h^\top T h)$ as above, $p\,r^\top = p\,g^\top O J/(h^\top T h)$ by~\eqref{P-eq:rankone}, so
$O J_A = (I - p\,g^\top/(h^\top T h))\,O J$ and every row of $O J_A$ lies in $\row(O J)$. Hence
$\ker(O J) \subseteq \ker(O J_A)$, the step rank cannot rise, and with block $j$ replaced $\ker M \subseteq \ker M_A$, so
$\dex$ cannot rise.
\end{proof}

\subsection*{B.2 Proof of Remark~\ref{P-rem:outlets}}

\paragraph{The response problem.} Fix a call at time $t$ and a piece of it, with held rows $A$ and $C_A$ of full row
rank. Rows of $A$ with a zero multiplier are allowed. On the piece the solution satisfies $C_A y = d_{t,A}$ and the
stationarity condition of the equality-constrained problem, where $d_{t,A}$ holds the entries of $d_t$ in $A$, whatever the signs of the multipliers. Writing a response
that keeps the held rows at equality as $\delta y = Z b$, with the columns of $Z$ a basis of $\ker C_A$, stationarity
gives $(Z^\top Q Z)\, b = -Z^\top D\,\delta\theta^{(t)}$. So on the piece the action schedule moves by
$\delta y = -T_A D\,\delta\theta^{(t)}$, which is the unique solution of
\begin{equation}\label{B-eq:resp}
  \min_{\delta y}\ \tfrac12\,\delta y^\top Q\,\delta y + (D\,\delta\theta^{(t)})^\top \delta y
  \quad\text{s.t.}\quad C_A\,\delta y = 0 .
\end{equation}
Since the objective of~\eqref{P-eq:qp} is quadratic in $(y, \theta^{(t)})$, expanding it around the solution shows that,
up to a term that does not depend on $\delta y$, the objective of~\eqref{B-eq:resp} equals
\begin{equation}\label{B-eq:respcost}
\begin{gathered}
  \sum_{k=0}^{H-1} \Bigl( \|\delta r_k\|^2 + \rho\,\|\delta a^k\|^2 + \kappa\,\|\delta \hat s_{k+1}\|^2 \Bigr),\\
  \delta \hat s_{k+1} = B \sum_{m\le k} \delta a^m, \qquad
  \delta r_k = \Phi\,\delta\hat s_{k+1} - \delta\theta_{t+k},
\end{gathered}
\end{equation}
since the logged levels and the forecasts are held fixed. An active capacity bound holds its edge flow at that stage
fixed, so its coordinate of $\delta y$ is zero. Call the other coordinates \emph{free}. An active storage row
constrains the change of one predicted level. When no storage row is active, the constraint of~\eqref{B-eq:resp} only
sets the held coordinates to zero, and $\delta y$ minimises~\eqref{B-eq:respcost} over the free coordinates without
further constraint.

\paragraph{Setting of the remark.} Throughout, $\kappa = 0$, $H = 3$, and the call lies on a locally affine piece with
active set $A$. Let $o$ be the action vector with $1$ on every outlet edge and $0$ elsewhere, and $\one$ the vector of
ones over regions ($\one_n$ over nodes). Every internal edge column of $B$ sums to zero and every outlet column to $-1$,
so $\one^\top \Phi B = \one_n^\top B = -o^\top$. The two conditions of the remark are: (O1) every region contains
exactly one outlet edge, so $\Phi B o = -\one$; and (O2) no storage row of an outlet node is active, and at each stage
of the horizon either every outlet flow bound is active (lower or upper, in any mix) or none is. Let $\mathcal K$ be
the set of stages at which they are active, $\Gamma$ the $3\times3$ lower-triangular matrix of ones,
$\Gamma_{\mathcal K}$ its columns for the stages not in $\mathcal K$, and
\begin{equation}\label{B-eq:pvec}
  \pi = -e_0^\top \bigl(\Gamma_{\mathcal K}^\top \Gamma_{\mathcal K} + \rho I\bigr)^{-1} \Gamma_{\mathcal K}^\top
  \in \mathbb{R}^{1\times 3}
\end{equation}
if stage 0 is not in $\mathcal K$, with $e_0$ the unit vector of stage 0 among the stages not in $\mathcal K$, and
$\pi = 0$ if stage 0 is in $\mathcal K$. For a vector $\beta \in \mathbb{R}^3$, the scalar problem
\begin{equation}\label{B-eq:scalar}
  \min_{\phi}\ \sum_{k=0}^{2} \Bigl(\sum_{m \le k} \phi_m + \beta_k\Bigr)^2 + \rho \sum_{m} \phi_m^2
  \quad\text{s.t.}\quad \phi_m = 0 \ (m \in \mathcal K)
\end{equation}
has the solution $-(\Gamma_{\mathcal K}^\top \Gamma_{\mathcal K} + \rho I)^{-1} \Gamma_{\mathcal K}^\top \beta$ on the
stages not in $\mathcal K$ (and zero on $\mathcal K$), so its stage-0 entry is $\pi\beta$.

\begin{lemma}[Outlet channel]\label{B-lem:outlet}
Under (O1) and (O2):
(a) for a target change equal in every region, $\delta\theta_{t+k} = \beta_k \one$, the response is
$\delta a^m = \phi_m o$ with $\phi$ the solution of~\eqref{B-eq:scalar}. It moves only outlet flows, equally at every
outlet, and changes no level of a node without an outlet.
(b) For any target change, the mean change of the first action's outlet flows, $\psi_0 = o^\top \delta a^0 / R$, equals
$\pi\,\bar u$, where $\bar u_k = \one^\top \delta\theta_{t+k}/R$ is the regional mean of the stage-$k$ target change.
\end{lemma}

\begin{proof}
(a) Take $\delta a^m = \phi_m o$. It changes only outlet flows and outlet-node levels. No storage row of an outlet node
is active (O2), the outlet bounds are active only at stages in $\mathcal K$, where $\phi_m = 0$, and other active bounds
concern internal edges, whose flows do not change. So $C_A \delta y = 0$. By (O1),
$\delta r_k = \Phi B \sum_{m\le k}\phi_m o - \beta_k \one = -\eta_k \one$ with $\eta_k = \sum_{m\le k}\phi_m + \beta_k$.
Writing $e$ also for the unit vector of edge $e$, the derivative of~\eqref{B-eq:respcost} with respect to the flow of edge $e$ at stage $m$ is
$2\sum_{k\ge m} (\Phi B e)^\top \delta r_k + 2\rho\,\delta a^m_e
= -2\sum_{k \ge m} \eta_k\,(\one^\top \Phi B e) + 2\rho\,\delta a^m_e$. On an internal edge both terms are zero. On an
outlet edge at a stage not in $\mathcal K$ it equals $2\sum_{k\ge m} \eta_k + 2\rho\,\phi_m$, the derivative
of~\eqref{B-eq:scalar} with respect to $\phi_m$, which vanishes at its solution. Every free coordinate therefore has zero
derivative, the held coordinates are zero, and by strict convexity on $\{C_A \delta y = 0\}$ this $\delta y$ is the
response.

(b) For a stage $m \notin \mathcal K$, the direction $w$ equal to $o$ at stage $m$ and zero elsewhere satisfies
$C_A w = 0$ by (O2), so the derivative of~\eqref{B-eq:respcost} along $w$ vanishes at the response. Since
$(\Phi B o)^\top \delta r_k = -\one^\top \delta r_k$ and
$\one^\top \delta r_k = -o^\top \sum_{m'\le k}\delta a^{m'} - \one^\top \delta\theta_{t+k}$, that derivative is
$2R\bigl(\sum_{k\ge m}(\sum_{m'\le k}\psi_{m'} + \bar u_k) + \rho\,\psi_m\bigr)$ with $\psi_{m'} = o^\top \delta
a^{m'}/R$. At stages in $\mathcal K$, $\psi_m = 0$. These are the optimality conditions of~\eqref{B-eq:scalar} with
$\beta = \bar u$, so $\psi = \phi^{\bar u}$, the solution of~\eqref{B-eq:scalar} with $\beta = \bar u$, and $\psi_0 = \pi\,\bar u$.
\end{proof}

\paragraph{The coefficient vectors.} Solving~\eqref{B-eq:pvec} for the four sets $\mathcal K$ that leave stage 0 free
gives, for every $\rho > 0$, a first entry
$-\bigl((\Gamma_{\mathcal K}^\top \Gamma_{\mathcal K} + \rho I)^{-1}\bigr)_{00} < 0$ and a last entry
\[
\begin{aligned}
  \mathcal K = \emptyset&:\ -\frac{\rho^2}{\rho^3 + 6\rho^2 + 5\rho + 1}, &\qquad
  \mathcal K = \{1\}&:\ -\frac{\rho}{\rho^2 + 4\rho + 2},\\
  \mathcal K = \{2\}&:\ -\frac{\rho}{\rho^2 + 5\rho + 2}, &\qquad
  \mathcal K = \{1,2\}&:\ -\frac{1}{3 + \rho},
\end{aligned}
\]
none of which vanishes. At $\rho = 1/100$ and $\mathcal K = \emptyset$,
\[
  \pi = -(1030100,\,10100,\,100)/1050601 .
\]

\begin{proof}[Proof of Remark~\ref{P-rem:outlets}]
By Lemma~\ref{B-lem:outlet}(a), a target change equal in every region moves only the outlets, equally, and no level of a
node without an outlet. By (b), the mean outlet flow of each call depends only on the single combination $\pi\,\bar u$ of the
regional mean targets in its horizon, which is $0$ if every first-stage outlet flow is held ($0 \in \mathcal K$) and
otherwise has a nonzero weight on its newest target (the last entries above).

For the window, let the call at $t_0+j$ have vector $\pi_j$, and let $U$ be the schedule changes that are equal in
every region at every step, $\delta\theta_{t_0+i} = u_i \one$. Let $\Pi$ be the $H' \times (H'+2)$ matrix whose row $j$
holds $\pi_j$ in columns $j, j+1, j+2$, and let $u = (u_0, \dots, u_{H'+1})$. By (a), on $U$ the first action of call $j$ moves by $(\Pi u)_j\, o$, so every
$u \in \ker \Pi$ gives a schedule change in $\ker M$. A functional of the current network totals,
$\sum_{k=0}^{2} w_k\,\one^\top\theta_{t_0+k}$, is identified only if it vanishes on these changes, that is, only if
$(w, 0, \dots, 0)$, with $w = (w_0, w_1, w_2)$, lies in $\row \Pi$. Suppose $\sum_j \gamma_j (\text{row } j) = (w, 0,\dots,0)$, and let $j \ge 1$ be
the largest index with $\gamma_j \neq 0$ and $\pi_j \neq 0$. Column $j + 2 \ge 3$ receives a nonzero entry only from row
$j$ among the rows used, since earlier rows end before it, and that entry is the nonzero last entry of $\pi_j$. This
contradicts the zero in column $j+2$, so only row 0 is used and $w \in \operatorname{span}(\pi_0)$. The network totals
of the current plan are thus identified in at most the one combination $\pi_0$ that the first call's mean outlet flow determines.
Moreover, any $(u_0, u_1, u_2)$ with $\pi_0 (u_0, u_1, u_2)^\top = 0$ extends to some $u \in \ker \Pi$, since each later
row $j$ with $\pi_j \neq 0$ can be cancelled by the choice of $u_{j+2}$, whose coefficient is nonzero, while a zero row
imposes no condition. The uniform current-plan changes not identified therefore span at least two dimensions of
$E_0 \ker M$, so $\dex \le 3R - 2$.
\end{proof}

\subsection*{B.3 Proof of Proposition~\ref{P-prop:nostorage}}

\begin{proof}[Proof of Proposition~\ref{P-prop:nostorage}]
Fix a call at time $t$ whose first action responds to the plan through $O J_A$ for a set $A$ of held rows that
contains no node storage row, and let $\delta y = J_A\,\delta\theta^{(t)}$ be the response with the rows of $A$ held
at equality. As shown at the start of B.2, this response to a plan change $\delta\theta^{(t)} =
(\delta\theta_t,\dots,\delta\theta_{t+H-1})$ has zero held coordinates and minimises~\eqref{B-eq:respcost} over the
free ones, and it is unique since $\rho > 0$. Let $u_k$ hold the free coordinates of $\delta a^k$, let $G_k = \Phi B_k$,
where $B_k$ holds the columns of $B$ for the edges that are free at stage $k$, and let $z_k = \Phi\,\delta\hat s_k$, so
that $z_0 = 0$ and $z_{k+1} = z_k + G_k u_k$. With $\kappa = 0$, \eqref{B-eq:respcost} is
$\sum_{k=0}^{H-1} \bigl(\|z_{k+1} - \delta\theta_{t+k}\|^2 + \rho\,\|u_k\|^2\bigr)$, and setting its derivative with
respect to $u_k$ to zero gives the optimality conditions
\begin{equation}\label{B-eq:costate}
  \rho\, u_k = -G_k^\top p_k, \qquad p_k = \sum_{\ell=k}^{H-1} \bigl(z_{\ell+1} - \delta\theta_{t+\ell}\bigr),
  \qquad k = 0, \dots, H-1,
\end{equation}
which, by strict convexity, characterise the response.

We first show that, for any changes $\delta\theta_t, \dots, \delta\theta_{t+H-2}$ of the entries that the call shares
with earlier calls (none if $H = 1$), some change of its newest entry $\delta\theta_{t+H-1}$ leaves its first action
unchanged. Set $p_0 = 0$ and, for $k = 0, \dots, H-1$, $u_k = -G_k^\top p_k/\rho$ and $z_{k+1} = z_k + G_k u_k$, and,
for $k \le H-2$, $p_{k+1} = p_k - z_{k+1} + \delta\theta_{t+k}$. Finally, let $\delta\theta_{t+H-1} = z_H - p_{H-1}$.
Then $p_k - p_{k+1} = z_{k+1} - \delta\theta_{t+k}$ for $k \le H-2$ and $p_{H-1} = z_H - \delta\theta_{t+H-1}$, so
the $p_k$ satisfy their definition in~\eqref{B-eq:costate}, and the $u_k$ satisfy the optimality conditions. Hence these
$u_k$, with zero held coordinates, form the response, and the change of its first action is zero since $p_0 = 0$.

Now consider the window. Since the first block of $M$ is $O J_{A_0} E_0$, every $\delta\vartheta \in \ker M$ has
$E_0\,\delta\vartheta \in \ker(O J_{A_0})$. Conversely, let $\delta\theta^{(t_0)} \in \ker(O J_{A_0})$, and set the
first $H$ entries of $\delta\vartheta$ to $\delta\theta^{(t_0)}$. For $j = 1, \dots, H'-1$ in turn, the call at
$t_0 + j$ reads $H - 1$ entries that are already set and one new entry, $\delta\theta_{t_0+j+H-1}$, and we choose the
latter as above, so that the call's first action does not change. The resulting $\delta\vartheta$ lies in $\ker M$,
with $E_0\,\delta\vartheta = \delta\theta^{(t_0)}$. Therefore $E_0 \ker M = \ker(O J_{A_0})$, and
$\dex = d_u - \dim\ker(O J_{A_0}) = \rank(O J_{A_0})$, which is at most $R$ by Lemma~\ref{P-lem:free}. Lastly, for
$H \ge 2$, $R < HR = d_u$.
\end{proof}

\section*{C. Proofs of Section~\ref{P-sec:free}}

The proofs use the response problem~\eqref{B-eq:resp} and its objective~\eqref{B-eq:respcost} of
Section~B.2: on a piece with held rows $A$, the change of the action schedule minimises~\eqref{B-eq:respcost}
subject to $C_A\,\delta y = 0$. When no storage row is held, this only sets the held coordinates to zero.

\begin{proof}[Proof of Lemma~\ref{P-lem:free}]
With $\kappa = 0$ and no active storage row, $\delta y$ minimises~\eqref{B-eq:respcost} over the free coordinates. The
derivative of~\eqref{B-eq:respcost} with respect to $\delta a^0$ is $2 B^\top \Phi^\top \sum_{k} \delta r_k + 2\rho\,\delta a^0$,
because $\delta a^0$ enters every $\delta\hat s_{k+1}$ through $B$. Setting its free coordinates to zero gives
\[
  \delta a^0_{\mathrm{free}} = -\tfrac{1}{\rho}\, B_{\mathrm{free}}^\top \Phi^\top \sum_{k=0}^{H-1} \delta r_k ,
\]
and the held coordinates of $\delta a^0$ are zero. So every response of the first action lies in
$\col(B_{\mathrm{free}}^\top \Phi^\top)$, padded with zeros on the held edges. Hence
$\rank(O J_A) \le \rank(B_{\mathrm{free}}^\top \Phi^\top) = \rank(\Phi B_{\mathrm{free}}) \le R$.
\end{proof}

We sampled calls of six-node networks with one node per region, drawn with the generator of Supplement~F (edge
probability 0.15) from four seeds, with $\rho = 0.01$. In 609 sampled calls with no storage limit active, the step rank equals
$\rank(\Phi B_{\mathrm{free}})$. In 55 of 63 sampled calls with a limit active, it does not (ranks computed modulo
three primes, with rational spot checks).

Section~\ref{P-sec:free} describes the following chain in words. With a two-step horizon and the same free edges
throughout the window, it gives the changes of the plan that no logged action reveals.

\setcounter{lemma}{0}
\renewcommand{\thelemma}{C\arabic{lemma}}
\setcounter{equation}{0}
\renewcommand{\theequation}{C\arabic{equation}}
\begin{lemma}[Benchmark with a two-step horizon]\label{C-lem:h2}
Let $H = 2$ and $\kappa = 0$, and suppose that every call of the window lies on a piece with the same held rows (for an inert call, those of an incident piece with nonempty interior), which include the same capacity bounds and no node storage row. Let $J^{0}$ and $J^{1}$ be the responses of the first action
to the current and the next target on that piece, and let $G = \Phi B_2$, where $B_2$ holds the columns of $B$ for the
edges that are free at stage 1. Then
\begin{equation}\label{C-eq:h2}
  J^{1} = \rho\, J^{0} \left(\rho I + G G^\top\right)^{-1}.
\end{equation}
Consequently, for every eigenvector $v$ of $G G^\top$, with eigenvalue $\nu$, the schedule change
$\delta\theta_{t_0+j} = \zeta^j v$, $j = 0, 1, \dots$, with $\zeta = -(1 + \nu/\rho)$, lies in the kernel of the window map
$M$ of~\eqref{P-eq:window}: to first order, this schedule change leaves every logged action of the window unchanged.
\end{lemma}

\begin{proof}[Proof of Lemma~\ref{C-lem:h2}]
Let $H = 2$, $\kappa = 0$, and let the piece hold the same capacity bounds and no storage row. Write
$\delta S = \Phi B\,\delta a^0$ for the change in the regional totals at the end of the first stage. It is linear in
$\delta a^0_{\mathrm{free}}$ and does not involve the plan. With $\delta a^0$ fixed, the free part $\delta a^1_{\mathrm f}$
of the second action enters~\eqref{B-eq:respcost} only through
\[
  \|\delta S + G\,\delta a^1_{\mathrm f} - \delta\theta_{t+1}\|^2 + \rho\,\|\delta a^1_{\mathrm f}\|^2 ,
  \qquad G = \Phi B_2 ,
\]
a ridge regression with no active constraint. Its minimum over $\delta a^1_{\mathrm f}$ is $e^\top W e$, with
$e = \delta S - \delta\theta_{t+1}$ and $W = \rho\,(\rho I + G G^\top)^{-1}$, by the identity
$I - G (G^\top G + \rho I)^{-1} G^\top = \rho\,(G G^\top + \rho I)^{-1}$. Minimising first over $\delta a^1_{\mathrm f}$
and then over $\delta a^0_{\mathrm{free}}$ gives the minimiser of the joint strictly convex problem, so
$\delta a^0$ minimises
\[
  \|\delta S - \delta\theta_t\|^2 + (\delta S - \delta\theta_{t+1})^\top W (\delta S - \delta\theta_{t+1})
  + \rho\,\|\delta a^0\|^2 .
\]
The plan enters this objective, through terms that involve $\delta a^0$, only in
$-2(\delta\theta_t + W\delta\theta_{t+1})^\top \delta S$ ($W$ is symmetric). The remaining plan terms do not depend on
$\delta a^0$, and the quadratic part in $\delta a^0$ does not depend on the plan. Hence $\delta a^0$ is a linear
function of $\delta\theta_t + W\delta\theta_{t+1}$ alone, and $J^1 = J^0 W = \rho\,J^0(\rho I + G G^\top)^{-1}$.

For the window, every call lies on the same piece, so $G$ and $W$ are the same at every call, and the first action of
the call at $t_0 + j$ responds to the plan only through $\delta\theta_{t_0+j} + W\,\delta\theta_{t_0+j+1}$ (its
logged level and forecasts are held fixed). Let $G G^\top v = \nu v$. Then $W v = \tfrac{\rho}{\rho+\nu} v$,
and for $\delta\theta_{t_0+j} = \zeta^j v$ with $\zeta = -(1 + \nu/\rho)$,
\[
  \delta\theta_{t_0+j} + W\,\delta\theta_{t_0+j+1} = \zeta^j \Bigl(1 + \zeta\,\tfrac{\rho}{\rho+\nu}\Bigr) v = 0 .
\]
Every block of $M$ in~\eqref{P-eq:window} therefore maps this schedule change, truncated to the entries
$\theta_{t_0},\dots,\theta_{t_0+H'}$ that the window reads, to zero, so it lies in $\ker M$. For a fixed window it
can be scaled to any size, including when $|\zeta| > 1$.
\end{proof}

In four six-node networks drawn in the same way, at $\rho = 0.01$, $|\zeta|$ ranges from about 17 to 550. Across 19 combinations of
network and $\rho$, with $\rho$ from $0.0005$ to $0.02$, the values computed numerically match~\eqref{C-eq:h2} to two
decimals.

\section*{D. Mixed-integer search for better estimator points}
\setcounter{table}{0}
\renewcommand{\thetable}{D\arabic{table}}

Section~\ref{P-sec:estimator} reports that the estimator often stops above a known better point of its own objective.
We asked whether a global search could find better points on a sample of windows. It found almost none, including
none of the points we already knew. We report it as a negative result, together with the check that makes it one.

\paragraph{Formulation.} With the logged inputs fixed, the data-misfit term of the loss~\eqref{P-eq:loss} depends on
$\vartheta$ only through the first action of each call in the window, and the persistence term depends on $\vartheta$
directly. We replace each call's programme~\eqref{P-eq:qp}, with the dynamics eliminated, by its KKT conditions:
primal feasibility, stationarity, nonnegative multipliers on the inequality rows, and complementarity between each
multiplier and its row's slack. Complementarity is imposed as a special ordered set of type one (SOS1), so no bound on
the multipliers is needed. The result is a mixed-integer quadratic programme in $\vartheta$, the action schedules, the
multipliers and the slacks, with objective $L$. Since $L \ge \mu\,\|\vartheta -
\vartheta_{\mathrm p}\|^2$, every $\vartheta$ with $L$ below the local estimate's loss $L_{\mathrm{loc}}$ satisfies
$|\vartheta_i - \vartheta_{\mathrm p,i}| \le (L_{\mathrm{loc}}/\mu)^{1/2}$. We impose this box together with
$\vartheta \ge 0$. The solver is Gurobi, with feasibility, integrality and optimality tolerances of $10^{-9}$, an
absolute gap tolerance equal to the verdict tolerance $10^{-6}(1 + L_{\mathrm{loc}})$ of
Section~\ref{P-sec:estimator}, four threads and 300~s per pair of window and noise level, started from the local estimate.

\paragraph{Verdicts.} Every incumbent is re-checked outside the solver. Each call's KKT conditions must hold to
$10^{-8}$ in primal feasibility, $10^{-7}$ in stationarity and $10^{-9}$ in the signs of multipliers and slacks, and the largest
$\min(|\upsilon_i|, |s_i|)$ over multipliers $\upsilon_i$ and slacks $s_i$ must be at most $10^{-8}$. The incumbent's
actions and levels must match the executor's to $10^{-7}$, and the loss recomputed by running the executor at its
$\vartheta$ must differ from the solver's objective by less than a tenth of the verdict tolerance. The verdicts are
taken in order of precedence. The search found a \emph{validated better point} if an incumbent passes and its loss is
below $L_{\mathrm{loc}}$ by more than the tolerance. Failing that, it found an \emph{executor witness} if an incumbent
fails the re-check but its executor loss is below $L_{\mathrm{loc}}$ by more than the tolerance. Failing that, the
verdict is a \emph{failed re-check} if any incumbent fails. Failing that too, it is a \emph{numerical failure} if the
solver ends with an unacceptable status, reports a finite bound above the best validated loss plus the tolerance, or
returns an incumbent that the code could not read. Otherwise the verdict is \emph{none found}, which means no qualifying detection and says
nothing about optimality. The solver's bound is recorded but never read as a
certificate. This is the final rule. Of the 48 records below, 47 were produced before it and keep only their final
incumbent, so for them it is applied to that incumbent alone.

In a pilot on 12 windows with 900~s each, the search proved global optimality in none, with root bounds of
0.01--0.03 against local losses of 0.03--6. In one pilot window it found a lower loss after 35~s. On that window a
formulation with indicator constraints had reported optimality, although its own model admits the lower loss, so we
kept only the SOS1 formulation.

\paragraph{Sample.} The 861 pairs of window and noise level of Section~\ref{P-sec:estimator} were split into strata by
configuration (four or six regions, $\kappa = 0$ or $3\times10^{-3}$), noise level, and whether the eight starts agree,
that is, whether at least two of them, counting the best, end with a loss within $10^{-6}(1 + L_{\mathrm{best}})$ of
the best loss $L_{\mathrm{best}}$. We drew four pairs per configuration and noise level, two from each agreement
stratum, or all of a smaller stratum and the rest from the other, at random with the seed recorded: 48 pairs of window
and noise level, from 46 distinct windows (two windows were drawn at two noise levels).

\paragraph{Results.} Over the 48 pairs, the search validated no better point, found one executor witness, produced 7
failed re-checks and no numerical failure, and in 40 pairs it found nothing that qualifies. In one of these 40, a
noise-free pair, it validated a point below $L_{\mathrm{loc}}$ by $5\times10^{-9}$, less than the tolerance. Gurobi
reported optimality in 4 pairs, all without noise and with $L$ about $10^{-7}$, where the gap was already below the
tolerance. In 6 of the 48 pairs the start was rejected before the solver ran.

The power check is the main result. In 16 of the 48 pairs we already knew a better point: the piece-constrained fit
(Section~\ref{P-sec:estimator}), with a loss lower than $L_{\mathrm{loc}}$ by about 0.8\% to 100\% of
$L_{\mathrm{loc}}$ and inside the box. The search found none of them in 300~s, after 9,700 to 87,000 branch-and-bound
nodes. In 13 of these 16 pairs the true plan itself beats $L_{\mathrm{loc}}$ by more than the tolerance. Passed to
the solver as a start, built from reference solves of each call, it met the programme's own tolerances in 1 of the 13.
The solver accepted it in 3 and found no incumbent within 60~s in the other 10, and the re-check then rejected 2 of the 3
for primal violations of $2$--$4\times10^{-8}$ against $10^{-8}$. Each call's programme is strictly convex but flat
(smallest Hessian eigenvalue 0.02), and at the true plan the executor's actions and those of a reference solve differ by
up to $10^{-4}$. In the two conditioning checks where the objectives were compared, the executor's point had the
lower objective. The re-check is therefore tighter than the inner programmes
support, and the search is weak at these tolerances. We found no sign of an error in the formulation.

\paragraph{The executor witness.} It is a window with six regions, $\kappa = 3\times10^{-3}$, noise 10\%, a step plan
and $t_0 = 8$. Its loss through the executor is 4.0266, against $L_{\mathrm{loc}} = 4.0371$, a decrease of 0.26\%,
about 2,100 times the tolerance. It moves $\vartheta$ by 1.07 in Euclidean norm, 1.3\% of the local estimate, mostly
in later schedule entries. The current plan moves by $5.3\times10^{-5}$. In the grading of
Section~\ref{P-sec:estimator}, the identified error is 0.1177 for both
points, $z^2$ is 16.740 for both ($z^2/\dex = 0.93$), and the two differ by $1.6\times10^{-4}$ standard errors in the
identified directions. This is consistent with a gain in loss that comes from entries the grade does not see, and so
with the account in Section~\ref{P-sec:estimator}, but establishes neither: no comparison held the current plan fixed
while changing the later entries, or the reverse. The point is not found on every run. In five
300~s runs of this window during development, not all on the final code, four found the same point at 270--300~s and one
found nothing, after 14,981 nodes against 17,289--20,473 for the others.

\paragraph{Failed re-checks.} All 7 are at $\kappa = 0$, 6 of them with six regions, and 2 are among the 16 windows
with a known better point. None has a saved incumbent whose executor loss is below $L_{\mathrm{loc}}$ by more than the
tolerance. In one of them an early-stopping rule, since removed, ended the search after 0.12~s, so that
window was in effect not searched.

\paragraph{Scope.} These results hold for this formulation, this start, this sample and this budget. They do not
bound how many windows hold a better point, and none-found verdicts do not certify the local estimates.

\section*{E. Estimator tail cases}
\setcounter{table}{0}
\renewcommand{\thetable}{E\arabic{table}}

This section gives the details behind the tail-case paragraph of Section~\ref{P-sec:estimator}. In addition, E.4
asks how often random revisions change the estimate, which complements the searched revisions of
Section~\ref{P-sec:revisions}. For the tail cases, the setting is that of Section~\ref{P-sec:estimator}: the eight
12-node networks with four and six regions, $\kappa = 0$ and $3\times10^{-3}$, ten-day windows starting on days 0, 8 and
16. Errors are relative to the median regional reference total. A refit is \emph{materially worse} than another fit when
its identified error is at least 0.5 percentage points higher and above 1\%.

\subsection*{E.1 The tail cases and refits from the true plan}

There are 18 tail cases ($z^2/\dex > 10$ at positive noise), from 17 windows: one window is a tail case at both noise
levels. Ten are at noise 1\% and eight at 10\%, nine are at $\kappa = 3\times10^{-3}$, 16 identify only part of the
current plan, and seven come from one network. For each, we refitted from the true plan on the same noisy logs. This is
an oracle start, not a method. In 16 of the 18, the refit reaches a lower objective, so the estimate stopped above a
better point of its own objective, and the witness gap of Section~\ref{P-sec:estimator} flags 15 of these 16. All 18
refits end with $z^2/\dex$ between 0.28 and 7.0. In the other two cases, both with four regions, $\kappa = 0$ and noise
1\%, the estimate has the lower objective. They are cases 1 and 2 of Section~E.3. In case 1 a restart from a strategy of
Section~E.2 later found a point below the original estimate, still 5.7\% from the true plan. Counting every lower point
now known, 17 of the 18 original estimates have a point with a lower objective, and in case 2 the original estimate is
the lowest point known. At the worst estimate, the profiled information at the true plan predicts a noise-free misfit
about 156 times the one observed.

\subsection*{E.2 Choices of starts}

We tested the strategies of Table~\ref{tab:E-strat} on 36 rows of window and noise level from 33 windows and seven
networks: the 18 tail cases, 12 controls at positive noise that are not tail cases (8 below the chi-square 0.99
quantile, 4 above it with $z^2/\dex \le 10$), and 6 noise-free windows where the estimator does not recover the
identified directions. Every strategy uses the estimator's own objective and keeps the original estimate as a
fallback. A candidate counts only if it is validated: its objective must be below the original's by more than the
tolerance, confirmed by the exact loss when the floating-point decrease is too small to trust. A candidate that cannot
be confirmed either way is ambiguous. By default the strategy returns the validated candidate with the lowest
objective, or the original estimate if there is none. A row with ambiguous candidates of lower floating-point objective
has a set of possible selections (one row each for B and H). A tail case is \emph{repaired}
when $z^2$ falls below the chi-square 0.99 quantile for every possible selection, and a control is \emph{harmed} when,
for some possible selection, it becomes such an exceedance or is materially worsened. Before the run we
fixed the reading of each strategy from $R$, the number of repaired tail cases, $S$, the number of networks they span,
and $H$, the number of harmed controls: \emph{harmful} if $H \ge 2$, a \emph{milestone} if $R \ge 12$, $S \ge 4$ and
$H = 0$, \emph{partial} if $R \ge 6$ otherwise, and \emph{none works within budget} if $R < 6$.

\begin{table}[h]
\centering
\caption{Strategies for choosing starts. Persistence is the plan $\vartheta_{\mathrm p}$ of~\eqref{P-eq:loss}.}
\label{tab:E-strat}
\small
\begin{tabular}{@{}lp{0.78\linewidth}@{}}
\toprule
A & 16 more random starts drawn as the original ones, read after 8 and after 16. \\
B & 8 starts that scale persistence by $1 + 0.3\,Z_r$, one standard normal $Z_r$ per region for all days, clipped at
zero: the marginals of A with coherence over time. \\
C & Continuation in window length: one path through $H' = 1, \dots, 10$, each stage started from the previous one. \\
D & Stopping: starts that hit the iteration cap rerun with a larger cap, and declined escapes from the stopping rule
re-evaluated. \\
G & 12 restarts from the best point, perturbed by 1\%, 5\% and 20\% of the regional reference, entrywise and coherent
over time, two each. \\
H & Continuation in $\mu$: one path from persistence through $\mu = 10^{-2}, \dots, 10^{-5}$, ending at $10^{-6}$. \\
Portfolio & A to D, G and H together. \\
E & One start at the true plan (oracle diagnostic, tail cases only). \\
\bottomrule
\end{tabular}
\end{table}

\begin{table}[h]
\centering
\caption{Outcomes on the 18 tail cases and 12 controls. Tail cases improved: certain improvement of the objective, for every possible selection.
Time: incremental worker time over the original eight starts, in thousands of seconds.}
\label{tab:E-res}
\small
\begin{tabular}{@{}lccccc@{}}
\toprule
Strategy & Repaired $R$ (networks $S$) & Harmed $H$ & Reading & Tail cases improved & Time \\
\midrule
A, 8 more  & 3 (2)  & 3 & harmful & 11 & 33.3 \\
A, 16 more & 4 (3)  & 3 & harmful & 13 & 66.7 \\
B          & 5 (4)  & 0 & none works & 12 & 29.7 \\
C          & 0      & 0 & none works & 0  & 17.9 \\
D          & 0      & 0 & none works & 0  & 1.9 \\
G          & 10 (5) & 1 & partial & 16 & 40.4 \\
H          & 2 (2)  & 1 & none works & 4  & 8.6 \\
Portfolio  & 11 (4) & 2 & harmful & 17 & 165.2 \\
E (oracle) & 14 (6) & -- & diagnostic & 16 & 1.6 \\
\bottomrule
\end{tabular}
\end{table}

No strategy reached the milestone (Table~\ref{tab:E-res}). The best, restarts from the best point (G), repaired 10 tail
cases in five networks and harmed one control, whose error rose from 11.3\% to 12.5\%. The portfolio repaired 11 but
harmed two. Taken together, the deployable strategies repaired 13 tail cases, all among the 15 that the start at the true
plan repairs on its own. That start is credited with 14 when it too must beat the original objective, because in two
cases its fit has the higher objective. Lower objective and better recovery do not always go together: in the
portfolio, 4 tail cases and 6 controls have a validated point with a lower objective that is materially worse in
recovery. Under the rule fixed before the run (at least 3 tail cases or 2 controls), this counts as a misalignment of
objective and recovery among the candidates.

\subsection*{E.3 Distant fits that match the actions}

The alias test asks whether a fit far from the true plan can reproduce the logged actions. It uses eight hand-picked
cases, five of them with four regions at $\kappa = 0$, so its results are case readings, not rates. Cases 1--4, 6 and
7 pair a competitor, the lowest-objective point among the original estimate and the candidates of Section~E.2 that are
materially worse than the start at the true plan, with the fits reached from the true plan. Cases 4 and 7 are controls
in which the true-plan side already has the lower objective. Case 5 has no competitor and only probes noise-free fits,
and case 8 is a clean control whose competitor is the original estimate.

\paragraph{Without noise.} Without noise and with $\mu = 0$, we polished every endpoint and called it an alias candidate
if its root-mean-square action residual is at most $10^{-4}$ of the median action capacity, its identified error is at
least 0.1\%, and its squared misfit is below 1\% of $\lambda_{\min}^{+}(F)\,(0.001\,\bar r)^2$. Here
$\lambda_{\min}^{+}(F)$ is the smallest positive eigenvalue of $F$, on the identified subspace, and the expression is a
local quadratic lower bound on the misfit at that distance. The floating-point test must pass and the exact squared
misfit must confirm the bound. In the initial polish, one distinct endpoint qualifies, in case 3. Its identified error is 0.31\%, its exact squared
misfit $7.4\times10^{-10}$, and the local lower bound at its actual distance is about $4\times10^{5}$ times larger. Its polish stopped after three iterations without meeting the stopping tolerance. In
case 5, a similar point 0.42\% from the true plan ended $1.8\times10^{-5}$ from it after the polish. No examined endpoint
at an identified error of 1\% or more qualifies. Case 4 comes closest: both of its ends sit about 2\% from the true plan
with a root-mean-square residual 1.03 times the threshold, and the competitor's end qualifies only under the loosest
pair of thresholds we tried (residual $10^{-3}$, distance 1\%).

Two further checks leave case 3 open. Along the straight line to the true plan from five selected endpoints, every
sampled interior point has a noise-free misfit above the endpoint's, before the misfit falls again towards the true
plan. The control behaves the same way, so the check does not discriminate. In eight restarts
from perturbations of case 3's point and of the control's, the control failed: none of its eight ends returned to the true
plan, and six went back to the 0.42\% point in the identified coordinates. By the rule fixed before the run, the case 3 result is therefore not read.
Case 3's own eight ends spread over identified errors of 0.12\% to 0.50\%, and none comes within $10^{-4}$ of the true
plan. Four of them, at 0.12\% to 0.38\%, have exact squared misfits of $2.2$--$7.0\times10^{-10}$. The other four have
$7.6\times10^{-10}$ (at 0.31\%), $1.3\times10^{-9}$ (at 0.38\%), $1.2\times10^{-5}$ (at 0.36\%), and no exact value
(at 0.50\%). Six of the eight pass the same thresholds, but they stay descriptive because the control failed. Whether
such points are joined to the true
plan by a flat valley or form a separate set is open.

\paragraph{With noise.} On the case's own noisy logs, the competitor is beaten by a fit from the true-plan side in cases
3, 4 and 7. In cases 1, 2 and 6 it is lower than every fit from the true-plan side that we have, by 1.2--1.8\% of the
objective. In case 2 this comparison rests on the floating-point loss, because the competitor's exact loss is
unavailable. Cases 1 and 6 keep the verdict fixed before the run, \emph{numerically unresolved}, because some of their
auxiliary profile solves failed. We then scaled the same noise draw by a factor from 1 down to 0 and followed both
branches. In case 1 the order flips between factors 0.5625 and 0.5, and the competitor's branch joins the true one in
the identified coordinates at 0.05625. In case 2 the order flips
between 0.3125 and 0.28125, and the competitor's branch stays 1.8\% away down to zero noise, where it keeps a clear
residual. In case 6 the competitor's branch joins in the current plan while its objective at zero noise stays 208 times
higher. Nothing here is certified, and the fits that stall make the branches describe the optimiser as much as the
objective.

\subsection*{E.4 How often random revisions change the estimate}

Section~\ref{P-sec:revisions} reports searched revisions that the estimator cannot detect. Here we ask how often random
revisions of the same size change its output. The setting is $\kappa = 0$, four and six regions, and 48 windows, one
for each configuration, network and plan type. One offset $o$ was drawn per configuration (seed 20261112, both
draws $o = 2$). With networks numbered 0--7 and plan types numbered 0 (constant), 1 (step) and 2 (event response), the
start day is entry $(\text{network} + \text{plan type} + o) \bmod 3$ of $(0, 8, 16)$, moving cyclically to the next
entry if that window is not eligible. The revision
size $\varepsilon$ is the largest departure of any executed future target from the plan in force on the window's first
day, as a share of the region's reference total. A \emph{level} revision shifts all later days of a region by a Gaussian
random walk over the replannings. A \emph{white} revision gives each target entry of each region, from the one that becomes
current at that replanning onwards, its own independent Gaussian increment at each replanning, and the increments
accumulate. Both paths are then rescaled so that
$\varepsilon = 1\%$. The fit is \emph{good} if $\mathrm{SSE}/\sigma^2 \le \chi^2_{\nu_f,\,0.99}$, where SSE is its action
misfit and $\nu_f$ is the number of scalar action observations minus the dimension of $\vartheta$. This is a fixed diagnostic
threshold, separate from the grading threshold of Section~E.2. The error is
\emph{material} if the identified error exceeds 1\%. A window is \emph{silent} if the error is material and the fit
good, and \emph{newly silent} if it is silent with the revision but not without it. The estimator runs at noise 1\%.

\begin{table}[h]
\centering
\caption{Newly silent windows under random revisions of 1\% (48 windows, $\kappa = 0$, noise 1\%). Intervals: 95\%
Clopper--Pearson, exploratory (the windows are not independent).}
\label{tab:E-rev}
\small
\begin{tabular}{@{}lcccc@{}}
\toprule
Revision & Silent without revision & Silent with revision & Newly silent & Interval \\
\midrule
Level & 12/48 & 23/48 & 12/48 (25\%) & 14--40\% \\
White & 12/48 & 18/48 & 7/48 (15\%)  & 6--28\% \\
\bottomrule
\end{tabular}
\end{table}

Level revisions make a quarter of the sampled windows newly silent and white ones 15\% (Table~\ref{tab:E-rev}), both
above the 10\% we set in advance as tolerable. Most new cases are threshold crossings rather than large errors. For level revisions, in 10 of
the 12 the unrevised error was 0.58--0.97\%, just under the 1\% line, and the revision added 0.15--1.0 percentage
points. The median shift of the identified plan between the unrevised and the revised fit is 0.69\% for level revisions
and 0.54\% for white ones. These rates describe the procedure as run, optimisation included: in 12 of the 96 revised
fits, the estimator returns an objective worse than that of the anchor plan.

\subsection*{E.5 The revision screen}

The search for revisions in Section~\ref{P-sec:revisions} screened candidate revisions with a first-order
approximation of the estimator on fixed pieces, and kept those with large predicted errors, subject to a predicted
action misfit that a chi-square test of the residuals of an unregularised least-squares fit on the unrevised pieces,
at level 0.01 and noise 1\%, with degrees of freedom the number of logged action entries minus $\rank M$, would detect
with probability at most one half. The threshold applied to the actual fit in Section~\ref{P-sec:revisions} is a
diagnostic rather than a calibrated test, since that fit is regularised and its pieces are selected. On the scale in
which revisions are measured, the eleven undetected revisions leave the estimate off by a root mean square of about
0.8--1.1\% per identified direction, and in each of the eleven windows the largest error in a single target exceeds
the revision.

\section*{F. Network generator}
\setcounter{table}{0}
\renewcommand{\thetable}{F\arabic{table}}

This section describes what the code that generated the networks and episodes of Section~\ref{P-sec:evidence} does.

\paragraph{Network.} A network has $n$ nodes, of which $\max(1, \operatorname{round}(0.3\,n))$ carry an outlet edge out
of the network (four at 12 nodes, seven at 24), placed on distinct random nodes. A spanning in-tree is built by taking a
random outlet node as the root and attaching the other nodes in random order, each by an edge pointing to a node
attached before it. Every node then has a directed path to an outlet. Each ordered pair of distinct nodes then
receives an edge independently with probability $p_{\mathrm e}$, equal to 0.15 at 12 nodes and 0.0717 at 24 nodes (the rounded
value of $0.15 \times 11/23$). A pair that already carries a tree edge is unchanged, so $(n-1)^2$ pairs can receive a new
edge, and the expected number of extra edges per node is about the same at both sizes, 1.51 and 1.58. In the eight networks of each size used
in Section~\ref{P-sec:prevalence}, the mean degree (twice the number of internal edges over $n$) is 4.77 at 12 nodes
and 5.08 at 24. Table~\ref{tab:F-draws} gives the remaining draws. The underlying random draws are independent and uniform unless
stated.

\begin{table}[h]
\centering
\caption{Draws of the generator (uniform on the stated range).}
\label{tab:F-draws}
\small
\begin{tabular}{@{}lp{0.58\linewidth}@{}}
\toprule
Quantity & Draw \\
\midrule
Internal edge capacity & $[0.5, 2.0]$ \\
Outlet edge capacity & $[1.0, 3.0]$ \\
Node storage $\bar s$ & $[5, 20]$ \\
Initial level & storage times a fraction in $[0.2, 0.6]$ \\
Nodes with inflow & each with probability 0.7, then one node drawn uniformly is made active in any case, so a node has
inflow with probability $0.7 + 0.3/n$ and the indicators are dependent \\
Mean inflow & raw value in $[0.2, 1.0]$ at nodes with inflow, rescaled so that the total is a share in $[0.2, 0.4]$ of
total outlet capacity \\
Inflow standard deviation & mean inflow times a coefficient of variation in $[0.1, 0.5]$ \\
Regions & a uniformly random assignment of nodes to $R$ regions of equal size \\
\bottomrule
\end{tabular}
\end{table}

\paragraph{Connected regions.} For the partitions of Section~\ref{P-sec:connected}, the code enumerates every balanced
partition of the 12 nodes whose regions are weakly connected, optionally with an outlet in every region, and picks one
uniformly from its own random stream. There are 10,395 balanced partitions into six pairs and 15,400 into four triples
before the connectivity condition. The 16 networks of that study use seeds 100 to 115. One of them (seed 109) has no
balanced partition into four connected regions with an outlet in each, so that arm has 15 networks.

\paragraph{Seeds.} The networks of Section~\ref{P-sec:prevalence} and Section~\ref{P-sec:estimator} use seeds 0 to 7.
Each seed spawns independent random streams from one root, for the network, the inflow event, the plan of each plan
type, and the inflow noise. The three plan types of a network therefore share the network, the event and the noise
draws, and the runs of Section~\ref{P-sec:drivers} that change $\kappa$ or $\rho$ reuse all of them.

\paragraph{Episodes and plans.} Every episode has one inflow event. It starts on a day drawn from 6 to 20, lasts four
days, and doubles the mean inflow and its standard deviation at two distinct nodes drawn from all $n$ (a node without
inflow is unaffected). The forecasts are the event-adjusted means. The realised inflow at a node is the forecast mean
plus its standard deviation times a standard normal draw, clipped at zero, and the realised level is clipped to
$[0, \bar s]$. Plans are drawn per region from the reference total $\bar r_r$, the region's total on day~0. A constant
plan has level $\bar r_r$ times a factor in $[0.5, 1.5]$. A step plan has a level before and a level after the step,
each drawn the same way, and a common step day drawn from 4 to 24. An event-response plan draws a base level the same
way, then a lead of 0 to 4 days and a depth in $[0.2, 0.8]$, and multiplies the base by one minus the depth in every
region that contains an event node, from the lead before the event's first day until its last. Schedules have 40 days,
enough for every call of a 30-day episode with $H = 3$. Windows start on days 0 to 20 and have $H' \in \{1, 2, 3, 4,
6, 8, 10\}$.

\paragraph{Feasibility.} Before each call, the code checks whether some action schedule within the capacity bounds
keeps every forecast level within $[0, \bar s]$ over the horizon, allowing a violation of at most $10^{-9}$. It first
tests the schedule of zero actions and solves a linear programme only if that test fails. If none exists, the episode ends. This never happened: every episode of the sweep, the connected-region
study and the outlet check ran its full 30 days. If the executor's programme returns no point although the check passed,
the code retries with its hard bounds relaxed further in three steps, by $4\times10^{-9}$, $4.4\times10^{-8}$ and then
$4.44\times10^{-7}$ in total. The code does not record whether this fallback fired. We therefore rebuilt every episode of the sweep, the connected-region study and the outlet check (2,193 episodes, 65,790 executor calls) with a counter on the retry. The fallback fired in none of the calls, and each rebuilt episode reproduces the logged mean action norm.

\paragraph{Outlet reserve.} In the check of Section~\ref{P-sec:outlets}, every outlet node receives a reserve of depth
300: 300 is added to its initial level and to its storage, and every regional target is raised by the reserve its
region contains. Everything else, including the random draws, is unchanged. On the 16 networks of that study, the
episode length plus the horizon, times the largest outflow capacity of any outlet node, is approximately 148.50--299.17, so the reserve is
deeper than an outlet can lose in an episode and no outlet reaches its floor.

\section*{G. Further results of the numerical study}

This section gives the results of Sections~\ref{P-sec:evidence} and~\ref{P-sec:estimator} that the main text
summarises, in the order of those sections.

\subsection*{G.1 Full-plan share and precision}

\paragraph{Window counts.} With one node per region, no complete window identifies the full plan, at 12 or at 24
nodes, and at 24 nodes 491 of 504 windows are complete. With several nodes per
region at 24 nodes, 321 of the 456 complete windows identify the full plan with eight regions, and 249 of the 483
complete windows with 12 regions.

\paragraph{Tracking cost of node-level costs.} With 12 nodes in four or six regions and up to $\kappa = 3\times10^{-3}$, the mean tracking error of an episode
(root mean square of the realised regional totals against their targets, relative to the reference totals) stays at
0.047--0.050, against 0.048--0.051 at $\kappa = 0$, while the capacity-normalised root mean square action grows by
11--15\% from $\kappa = 0$ to $3\times10^{-3}$. In contrast, $\kappa = 1$ is a stress test that roughly doubles the tracking error or more (0.097--0.139).

\paragraph{Precision at 24 nodes.} With $\rho = 0.01$ and $\kappa = 0$, three nodes per region match the 12-node
figure at a precision ratio of one (0.94 of the complete windows that identify at least one direction, against 0.95
at 12 nodes) but reach a
ratio of three less often (0.38), while two nodes per region reach one in 77\% of windows and three in none.

\paragraph{Target construction.} Since the comparisons of Section~\ref{P-sec:share} are between partitions of the same
networks, they also depend on how the targets of the different partitions relate. The targets are drawn separately
for each partition of a network, from the same random draws, and therefore the targets for fewer, larger regions are
not sums of the targets for smaller ones. At 12 nodes, when the targets for larger regions are instead sums of targets drawn for
the individual nodes, the number of windows that identify the full plan rises from 321 to 411 of 504 with four regions
(and is higher in all eight networks), and from 277 to 295 with six.

\subsection*{G.2 Two windows}

The two ways in which a window helps (Section~\ref{P-sec:windows}) can be seen in two individual windows. In the first
(constant targets, 12 nodes in four regions, $\kappa = 3\times10^{-4}$, $t_0 = 0$), the strength of the weakest
identified direction is $3.1\times10^{-4}$ after one step and $0.262$ after three and after ten, whereas ten
repetitions of the first step's response would reach only $9.9\times10^{-4}$. In the second (12 nodes in six regions,
$\kappa = 1$), the weakest strength rises from $2.6\times10^{-4}$ after three steps to $0.19$ after ten, although the
current plan is no longer read after the third call. Therefore, in that window, the gain comes from constraining the
later entries.

\subsection*{G.3 Reading rules of the robustness checks}

The rules below were specified before the checks of Section~\ref{P-sec:connected} were run. They are applied in the
order given, and the first that applies gives the reading. We summarise them here.

\paragraph{Connected regions.} The comparison is \emph{inconclusive} if fewer than 12 networks are retained, if fewer
than 70\% of the planned windows are matched, that is, both runs contain a complete window for the same network, plan type and anchor day, or if the random partition's full-plan share is below 0.30, so that there
is little to lose. Otherwise, the result \emph{fails} if the connected partition loses less than 0.10 of full-plan
share when the storage limits are removed, or keeps less than half of the random partition's share. It \emph{holds} if
the mean difference in exact full-plan share between the connected and the random partition, pooled over plan types,
and every such difference with one network left out, are no worse than $-0.10$, which is a descriptive tolerance
rather than a statistical test, and if the connected partition still loses at least 0.10 of full-plan share when the
storage limits are removed, i.e.\ its share falls by at least 0.10. Otherwise, the result is \emph{weakened}.

\paragraph{Outlet reserve.} The retention ratio is the ratio of the full-plan share with the reserve to that without
it, each being the mean of per-network shares on matched windows. Since some windows are not complete, we also bound
the shares over all windows, by counting the windows whose $\dex$ is not resolved first as failures and then as
successes, and bound the retention ratio by dividing the lower bound with the reserve by the upper bound without it,
and vice versa. A run in which an outlet floor becomes active with the reserve, or any failed integrity check, would make the check \emph{invalid}.
The reading is \emph{inconclusive} if fewer than 12 networks are retained, fewer than 70\% of the planned windows are
matched, the share without the reserve is below 0.30, the re-solve without limits gives the fall in share for fewer than 12
networks or on fewer than half of the matched windows (counting only windows complete in both reserve solves), or the
bounds over all windows on the reserve share lie on both sides of 0.10, i.e.\ the lower bound is below 0.10 and the
upper bound is at or above it. Otherwise, the result
\emph{depends on reachable outlet floors} if the share with the reserve is below 0.10, and a share with the reserve of
at least 0.10 that does not fall by 0.10 when the reserve runs are re-solved without node storage limits (on their own
windows complete in both solves) is an anomaly. In the remaining cases, the reading is inconclusive if the bounds over
all windows on the retention ratio lie on both sides of 0.5, in the same sense. Otherwise, the result \emph{holds} if the retention
ratio is at least 0.5 and every leave-one-network-out ratio is at least 0.5, and any other case is read as partly
dependent on outlet floors.

\subsection*{G.4 Connected regions}

Here, connected means weakly connected, which does not give every node a directed route to an outlet. Note also that
changing the partition changes the schedule it induces. The noise-aware differences, connected minus random, are
$-0.076$ with six regions, $-0.049$ with four and $+0.004$ with four regions and an outlet in each, and the connected partitions' matched windows
that are also complete in the solve without node storage limits number 957, 967 and 907.

\paragraph{Plan types and the inflow event.} The effect varies by plan type and by network. With six regions, for
example, the event response loses most ($-0.124$ exact and $-0.139$ noise-aware, against $-0.033$ and $-0.021$ for
constant targets and $-0.065$ and $-0.071$ for steps). Moreover, in 7 of the 16 networks with six regions, the
connected partition moves the inflow event from one region to two, and those networks lose on average in every plan
type ($-0.31$ for event responses, $-0.18$ for steps, $-0.11$ for constant targets, although one of them gains 5 points
on event responses). In contrast, the other 9 gain slightly on average ($+0.02$ to $+0.03$). Note, however, that the
partition changes more than the number of regions the event touches, so this split does not isolate the event as the
cause.

\paragraph{Two networks without full-plan windows.} In two networks, no window identifies the full plan with connected
regions. With four regions, one goes from 36 of 63 full-plan windows to none. In that network, one of the connected
regions has no outlet, its only exit is often saturated and its incoming flows are often zero, and none of that
region's three current-plan entries is involved in any identified direction in 53 of the 63 windows. With six regions, another goes from 41 of 63 to
none, with the unidentified directions spread over all six regions. However, at $\kappa = 3\times10^{-3}$ it
identifies the full plan in 47 of 63 windows.

\paragraph{Which limits account for the gains.} We take four of these networks, with their random and connected
partitions, and, at every logged call, remove one storage limit that is active with a positive multiplier at a time,
with every other active row held fixed as in Proposition~\ref{P-prop:one}. We credit a step-rank gain to a limit when
the call's step rank is one higher with the limit held than with it released. Counting limit occurrences pooled over
overlapping windows, ceilings account for 28--48\% of the step-rank gains, almost all of those at nodes without an
outlet, while 62--90\% of the gains from floors are at outlet nodes. No limit on the first predicted level raises the
step rank, as Remark~\ref{P-rem:today} states. Moreover, removing all node storage limits in the same way leaves no
full-plan window in these networks. On the same occurrences (four 12-node networks at $\kappa = 0$, random and connected partitions into four and six regions, each limit counted at each call at which it is active, in each overlapping window), releasing one limit lowers $\dex$ in 2,261 of 29,796 cases (7.6\%) and raises it in 484. Of the 2,261 cases, 2,146 coincide with a step-rank gain, so a limit raises $\dex$ at an unchanged step rank in 115 (5.1\%). Releasing a ceiling lowers $\dex$ in 953 of 8,848 cases (10.8\%), releasing a floor in 1,308 of 20,948 (6.2\%).

\subsection*{G.5 Outlets kept off their floors}

In four of the networks with their connected partitions, an outlet floor is active somewhere in the horizon at
58--64\% of executor calls, and most floor gains sit at outlet nodes (G.4). In level coordinates shifted by the reserve, the reserve is the same executor with every outlet floor moved to
$-300$. Schedules, events and inflows with the reserve are paired with the runs without it. However, the trajectory, and with it the pieces the calls visit, can
change. In every episode with the reserve, no outlet floor became active, the predicted outlet slack stayed positive
over every horizon, and no outlet ran short.

\paragraph{Further readings.} Without the reserve, re-solving the logged calls without the outlet floors alone lowers
the full-plan share from 0.471 to 0.264 with six regions and from 0.597 to 0.309 with four, and removes all of it
(0.614 to 0) when every region has an outlet. With the reserve, random partitions give a retention ratio of 0.62 with six regions and 0.54 with four,
and in the three connected configurations the noise-aware ratios are within 0.02 of the exact ones. Both runs use the regional reference totals before the reserve is added, so the noise-aware threshold is the same in both runs. With six connected regions and the reserve,
re-solving without the limits at nodes without an outlet but with outlet ceilings kept leaves no full-plan window
(against 0.358 on its 912 windows), while removing outlet ceilings alone changes almost nothing. Furthermore, removing
every node storage limit leaves no full-plan window in any configuration. Among the 24 cases with four regions that
have a region without an outlet and a positive share without the reserve, one network falls from 0.59 to 0.13. With
six regions and four outlets, every partition has a region without an outlet, and two cases fall to a share of zero
there.

\paragraph{Network totals.} In the cases with four regions that do not have an outlet in every region, 587 complete
windows of the runs with the reserve identify the full plan, and with it both network totals of Section~\ref{P-sec:connected}.

\paragraph{Numerical check of Remark~\ref{P-rem:outlets}.} The common outlet response has the same form as the drain's
response on the free piece of Section~\ref{P-sec:worked} (second row of the free piece's map in
Table~\ref{P-tab:pieces}), since both solve a scalar problem of the form of~(\ref{B-eq:scalar})
(Section~B.2). In the cases with an outlet in every region, the first-action maps show the predicted
outlet-only response at every call in 974 of the 1,333 complete windows. In all of these, $\dex \le 3R - 2$ and the
target changes that the remark predicts to be invisible, which are equal in every region, are indeed invisible (130
of them identify no network total since their first call holds every first-day outlet flow at a bound), and every
window that reaches $3R - 1$ (33 windows) contains a call at which the prediction fails.

\subsection*{G.6 The estimator}

\paragraph{Search.} From a given start, the estimator runs the executor, holds every call's active set and takes a
Gauss--Newton step on the resulting affine map, with backtracking on $L$. If no step lowers $L$, it minimises $L$
exactly over the current pieces and, if that fails too, it tries the neighbouring pieces at calls where the current
candidate plan lies on the boundary between two pieces. A candidate is accepted only if re-running the executor
confirms that $L$ fell. The estimator stops when none of the moves it checks lowers $L$ by more than a small relative
tolerance, or after 150 iterations. The estimator uses eight starts, namely persistence and seven perturbations that add Gaussian
noise with standard deviation 30\% of each persistence entry, clipped at zero, and returns, over the fits from these
eight starts, the one with the lowest $L$.

\paragraph{Grading.} Let $e$ be the error of the estimated current plan and $F$ the matrix~\eqref{P-eq:profiled}. We compute $F$ and its rank $\dex$ in rational arithmetic, never with a floating-point cutoff. The error along the identified directions is measured in the $\dex$ leading eigenvectors of the floating-point representation of $F$, and $z^2 = e^\top F e/\sigma^2$ uses the same matrix. Of the 287 graded windows, 148 have $\dex$ equal to the dimension of $F$, so these eigenvectors span the whole space. In the other 139, the smallest positive eigenvalue of $F$ is at least $3.3\times10^{-8}$ of the largest, so rounding moves the subspace they span by an angle of at most about $10^{-7}$.

\paragraph{Further results.} With noise, the median over windows of the ratio of the estimator's $z$ to the matched
fit's $z$ is 1.01 at noise 1\% and 1.07 at 10\% (interquartile ranges 1.00--1.12 and 0.96--1.35). Tail statistics pool windows within a configuration, and the splits by window start and
plan type pool the configurations. With noise, the mean of $z^2/\dex$ is 1.3--13.6, the 95th percentile 2.0--20 and
the maximum 672. Without noise, the estimator recovers every identified direction to within $10^{-5}$ of the median regional
reference total in 63\%, 90\% and 69\% of windows starting on days 0, 8 and 16, and in 88\% (constant), 75\% (step)
and 59\% (event response) by plan type. At noise 10\%, the estimator is worse than persistence in 87--98\% of the
windows that identify the full plan, and five matched fits are missing across two configurations.

\paragraph{Tail cases.} We refer to a pair of window and noise level as a \emph{tail case} when $z^2/\dex > 10$ at
positive noise, and say that a refit \emph{repairs} it when its $z^2$ falls below the chi-square 0.99 quantile. On 18
tail cases, from 17 windows, we tried several ways of choosing starts that do not use the true plan. Each strategy
returns the candidate with the lowest objective whose decrease over the original estimate is confirmed, or the
original estimate if there is none. We required in advance at least 12 repairs, spread over at least four networks,
with no control case, i.e.\ one of a set of window and noise pairs outside the tail cases, harmed under the rule of
E.2, and no strategy met this requirement. The best single strategy repaired 10, against 14 for a start at the true
plan, and 17 of the 18 original estimates have a known point with a lower objective (E.1 and E.2).

\paragraph{Distant fits.} Without noise and without the prior term, we also asked whether a fit far from the true plan
reproduces the logged actions. No examined end point with an identified error of 1\% of the median regional reference
total or more did so, in the sense of a root-mean-square action residual of at most $10^{-4}$ of the median action
capacity with a matching bound on the squared misfit. However, near-exact fits at 0.1--0.4\% exist, and whether they
are separate plans remains open (E.3).

\paragraph{Mixed-integer search.} A mixed-integer search for better points on 48 pairs of window and noise level, with
a budget of 300~s per pair, found no independently validated improvement larger than the tolerance of the verdict,
and none of the 16 known better points, while one new point, when the executor was re-run on it, lowered the objective
but barely moved the graded estimate (D).